\documentclass[aps,prl,reprint,letterpaper,longbibliography,nofootinbib,floatfix]{revtex4-2}

\usepackage[T1]{fontenc}
\usepackage{lmodern}
\usepackage{amsmath,amssymb,bm,mathtools,array,booktabs}
\usepackage{microtype}
\usepackage{xcolor}
\usepackage{tikz}
\usetikzlibrary{arrows.meta,positioning,calc}
\usepackage[colorlinks=true,linkcolor=blue!55!black,citecolor=blue!55!black,
  urlcolor=blue!55!black]{hyperref}

\newcommand{\dd}{\mathrm d}
\newcommand{\ii}{\mathrm i}
\newcommand{\ee}{\mathrm e}
\newcommand{\cA}{\mathcal A}

\newcommand{\cG}{\mathcal G}

\newcommand{\cM}{\mathcal M}
\newcommand{\cN}{\mathcal N}
\newcommand{\cO}{\mathcal O}
\newcommand{\cX}{\mathcal X}

\DeclareRobustCommand{\Mhat}{\widehat{\mathcal M}}

\DeclareRobustCommand{\orcidlink}[1]{%
  \,\href{https://orcid.org/#1}{%
    \raisebox{-0.2ex}{\begin{tikzpicture}[x=1pt,y=1pt]
      \fill[lime!70!green!85!black] (0,0) circle (4.5);
      \draw[white,line width=0.65pt] (-1.8,-2.0) -- (-1.8,0.9);
      \fill[white] (-1.8,1.9) circle (0.45);
      \draw[white,line width=0.65pt] (-0.3,-2.0) -- (-0.3,2.0) -- (1.0,2.0)
        arc (90:-90:2.0) -- cycle;
    \end{tikzpicture}}%
  }%
}
\begin{document}

\preprint{KA-TP-36-2026, P3H-26-098}

\title{Compact Multiloop Amplitudes from Schwinger-Parameter Geometry}

\author{Yingxuan Xu\orcidlink{0000-0001-6135-8864}}
\email{yingxuan.xu@kit.edu}
\affiliation{Institute for Theoretical Physics, KIT, Wolfgang-Gaede-Stra{\ss}e 1, 76131 Karlsruhe, Germany}

\begin{abstract}
The simplicity of scattering amplitudes is lost when they are
expressed in terms of individual Feynman integrals.
We show that this simplicity can be preserved in Schwinger's
parametrization, where different Feynman diagrams form a common
geometric space. Gauge invariance, ultraviolet and infrared singularities,
and causality can thus be understood from its geometry. By eliminating the need to solve individual Feynman integrals, this representation turns otherwise intractable multiloop amplitude calculations into routine numerical computations. We demonstrate its power by calculating two-loop top-Yukawa and
Higgs self-coupling contributions to Higgs-pair and triple-Higgs
production with exact masses in the physical scattering region,
requiring only seconds and minutes, respectively, on a personal laptop.
\end{abstract}

\maketitle

\begin{tikzpicture}[remember picture,overlay]
  \node[anchor=north east,xshift=-0.75in,yshift=-0.42in]
    at (current page.north east) {\small KA-TP-36-2026, P3H-26-098};
\end{tikzpicture}

\section*{Introduction}

Many physical properties of scattering amplitudes emerge from relations
between Feynman diagrams. Gauge invariance, for example,
requires cancellations between different diagrams, while ultraviolet
and infrared factorization relate their singular contributions.
However, conventional calculations organize scattering amplitudes
in terms of individual Feynman integrals, making these physical
relations difficult to exploit during the calculation.

Conventional multiloop calculations proceed by expressing tensor
integrals in terms of scalar integrals, which are then reduced to
a basis of master integrals~\cite{Passarino:1978jh,Chetyrkin:1981qh,
Laporta:2000dsw,Klappert:2020nbg,Henn:2013pwa}.
This approach has enabled increasingly precise theoretical
predictions for particle collisions at the LHC, with further
precision required for the High-Luminosity LHC
(HL-LHC)~\cite{ZurbanoFernandez:2020cco}.
As the number of external particles grows, however, the tensor
decomposition becomes increasingly complicated, and new integral
families, reduction systems, and master integrals must be
constructed for each process.
Can we calculate scattering amplitudes without first decomposing
them into scalar integrals? Ideally, such a formulation should
also make the physical relations between Feynman diagrams manifest.

Schwinger's parametrization~\cite{Schwinger:1951nm}
overcomes both obstacles.
Gaussian integration evaluates the loop momenta analytically for
numerators of any tensor rank, bypassing decomposition into scalar
integrals.
At the same time, expressing all diagrams in a common parameter space
keeps the relations between them manifest, so that gauge invariance,
ultraviolet and infrared singularities, and causality all become
geometric properties of this space (see
Refs.~\cite{Bern:1990cu,Bern:1991aq,Strassler:1992zr,
Schmidt:1994aq,Schubert:2001he,Edwards:2019eby} for string-inspired and
worldline formulations, mostly at one loop).

Because the Gaussian integration depends only on the loop order, adding
external legs or nonplanar topologies introduces no new reduction
bottlenecks.
We verify this framework against published exact-mass form factors for
two-loop Higgs-pair production, and then compute massive five-point
two-loop top-Yukawa and Higgs self-coupling contributions to
triple-Higgs production directly in the physical region, where
$3m_H>2m_t$ permits on-shell top-quark pairs and invalidates the $1/m_t$
expansion.

\section*{Scattering Amplitudes in Schwinger Parameters}

In Schwinger's parametrization, each propagator is
represented by an integral over a parameter $t_e$
(originally called a proper-time parameter by Schwinger),
\begin{equation}
  \frac{1}{q_e^2-m_e^2+\ii 0}
  =-\ii\int_0^\infty\dd t_e\,
  \ee^{\ii t_e(q_e^2-m_e^2+\ii 0)}.
  \label{eq:schwinger}
\end{equation}
Here $q_e$ and $m_e$ denote the momentum and mass
in the propagator, respectively. The product of propagators can thus be written as
an exponential of a quadratic function of the loop momenta.

For a diagram $G$ with $L$ loops, the quadratic function
can be written as
\begin{equation}
  \sum_e t_e(q_e^2-m_e^2)
  =
  \sum_{a,b=1}^{L}M_{ab}
  (\ell_a-\ell_a^*)\cdot(\ell_b-\ell_b^*)
  -\Phi_G.
  \label{eq:complete-square}
\end{equation}
Here $\ell_a$ is the $a$-th loop momentum and
$M$ is an $L\times L$ matrix.
The values of $\ell_a^*$ are determined by
\begin{equation}
  \left.
  \frac{\partial}{\partial\ell_a^\mu}
  \sum_e t_e(q_e^2-m_e^2)
  \right|_{\ell=\ell^*}=0,
  \label{eq:stationary-momenta}
\end{equation}
so that the quadratic function contains no terms
linear in $\ell_a-\ell_a^*$.
The remaining term $\Phi_G$ is independent of
the loop momenta.

If the numerator is independent of the loop momenta,
the integrals over the loop momenta are simply Gaussian integrals.
For a general tensor numerator, we shift
$\ell_a=\ell_a^*+\xi_a$ so that the numerator becomes
a polynomial in $\xi_a$.
Upon integrating over $\xi_a$ against
$\exp(\ii\sum_{c,d}M_{cd}\,\xi_c\cdot\xi_d)$, all odd
powers of $\xi_a$ vanish, while the rank-two tensor
integral satisfies
\begin{equation}
  \frac{\int\prod_{r=1}^{L}\dd^D\xi_r\,\xi_a^\mu\xi_b^\nu\,
  \ee^{\ii\sum_{c,d}M_{cd}\,\xi_c\cdot\xi_d}}
  {\int\prod_{r=1}^{L}\dd^D\xi_r\,
  \ee^{\ii\sum_{c,d}M_{cd}\,\xi_c\cdot\xi_d}}
  =\frac{\ii}{2}(M^{-1})_{ab}g^{\mu\nu}.
  \label{eq:wick-contraction}
\end{equation}
Higher-rank tensor integrals reduce to sums of
products of this two-point factor by Wick's theorem.
The same rule therefore applies to numerators of any
tensor rank, allowing each Feynman diagram to be
evaluated directly without decomposing it into
scalar integrals.

After integrating out the loop momenta, only the Schwinger
parameters $t_e$ remain as integration variables.
Their number can be further reduced by writing
$t_e=\tau\alpha_e$ with $\tau=\sum_e t_e$, under which
$\Phi_G(t)=\tau\Phi_G(\alpha)$.
The integral over $\tau$ can be performed analytically,
leaving an integral over the simplex
\begin{equation}
  \Delta_G=
  \left\{\alpha_e\geq0:\sum_e\alpha_e=1\right\}.
\end{equation}
By summing over all contributing diagrams, the scattering
amplitude at $L$ loops can be written as
\begin{equation}
  \cA_L
  =\sum_G\frac{1}{S_G}
  \int_{\Delta_G}\!\dd\mu_G(\alpha)\,
  \widehat{\cG}_G[\cN_G](\alpha),
  \label{eq:AL-simplex}
\end{equation}
where $S_G$ is the symmetry factor of diagram $G$,
and $\widehat{\cG}_G[\cN_G](\alpha)$ is the resulting
simplex density, linear in the numerator $\cN_G$, obtained by
the loop-momentum and $\tau$ integrations described above.
The integration measure is
$\dd\mu_G=\delta(1-\sum_e\alpha_e)\prod_e\dd\alpha_e$.
The explicit expression for $\widehat{\cG}_G[\cN_G]$, retaining
exact mass and kinematic dependence, is given in
Appendix~\ref{app:wick}.

The Schwinger parametrization reveals a geometric
relation between different Feynman diagrams.
Since each parameter $\alpha_e$ corresponds to an
internal line, setting $\alpha_e=0$ eliminates line~$e$:
the particle no longer propagates, and the two ends of
the line merge into one vertex.
If the contraction preserves the number of loops,
the quantities $M$, $\ell^*$, and $\Phi_G$ reduce
to those of the contracted graph $G/e$, and the
integration region of $G/e$ is a boundary of $\Delta_G$,
\begin{equation}
  \left.\Delta_G\right|_{\alpha_e=0}
  \simeq\Delta_{G/e}.
  \label{eq:boundary-contraction}
\end{equation}
Different diagrams can therefore share a boundary
on which $M$, $\ell^*$, and $\Phi_G$ coincide.
By identifying these boundaries, the entire amplitude
can be represented on a single Schwinger-parameter space
(or proper-time space, following Schwinger's 1951
paper~\cite{Schwinger:1951nm}),
\begin{equation}
  \cX_L=\left(\bigsqcup_G\Delta_G\right)/{\sim}.
  \label{eq:schwinger-space}
\end{equation}
Contributions that reduce to the same contracted
graph $G/e$ share the same algebraic structure on this
boundary and can be combined directly on $\cX_L$.

\section*{Physical Structures on the Schwinger-Parameter Space}

Gauge invariance requires the amplitude to vanish when
the polarization vector $\varepsilon_1$ of an external
gauge boson is replaced by its momentum $p_1$.
In momentum space, this cancellation occurs between
different Feynman diagrams carrying different
propagators and loop-momentum routings, making it
difficult to combine them directly.
In Schwinger parameters, by contrast, the cancelling terms
localize onto the shared boundaries of $\cX_L$,
where they cancel algebraically.

To see how this boundary cancellation arises, consider
the simplest example: an external photon of momentum
$p$ attached to a fermion line inside an arbitrary
multiloop diagram $G$.
We denote the fermion momenta before and after the vertex by $q_-$ and
$q_+$, and write the fermion propagator without its overall factor of
$\ii$ as $S(q)=(\gamma\cdot q-m)^{-1}$.
Replacing the polarization vector by $p=q_+-q_-$ then gives
\begin{equation}
  S(q_+)\gamma\cdot p\,S(q_-)
  =S(q_-)-S(q_+).
  \label{eq:fermion-ward}
\end{equation}
Each term on the right-hand side cancels one of the
two adjacent fermion propagators, contracting $G$ to
a graph $H=G/e$ with one fewer line.
Now consider the neighboring diagram $G'$ in which the
photon is inserted on the adjacent side of the next
vertex along the fermion line.
Applying Eq.~\eqref{eq:fermion-ward} to $G'$ cancels
its connecting propagator $e'$ and produces the same
contracted graph $H=G/e=G'/e'$, with the opposite sign.
For a closed fermion loop, or for on-shell external
fermions, all contracted contributions pair up in
this way.

In Schwinger parameters, cancelling a propagator denominator
turns its $t_e$ integral into a total derivative.
With $D_e=q_e^2-m_e^2$, Eq.~\eqref{eq:schwinger} gives
\begin{equation}
  -\ii(D_e+\ii 0)\ee^{\ii t_e(D_e+\ii 0)}
  =-\partial_{t_e}\ee^{\ii t_e(D_e+\ii 0)}.
\end{equation}
Integrating over $t_e$ therefore localizes the
contribution to the boundary $t_e=0$.
After integrating out the loop momenta and the overall
scale $\tau$, any loop-preserving contraction $H=G/e$
satisfies
\begin{equation}
  \int_{\Delta_G}\!\dd\mu_G\,
  \widehat{\cG}_G[(D_e+\ii 0)K]
  =
  \int_{\Delta_H}\!\dd\mu_H\,
  \widehat{\cG}_H[K],
  \label{eq:scaled-pinch}
\end{equation}
where $K$ is the remaining numerator.
This identity is derived in dimensional
regularization~\cite{tHooft:1972tcz} in Appendix~\ref{app:ward}.
Although the neighboring diagrams $G$ and $G'$ live on
distinct simplices $\Delta_G$ and $\Delta_{G'}$, their
contracted pieces both collapse onto the same shared
boundary $\Delta_H$ with the same $\widehat{\cG}_H$.
Because $\widehat{\cG}_H$ is linear in the numerator,
their numerators cancel directly on $\Delta_H$.

The same boundary mechanism applies to non-Abelian
gauge theories.
In Yang--Mills theory in the background-field Feynman
gauge~\cite{Abbott:1980hw}, external gluons act as a classical
background coupled to quantum loop gluons, and contracting a
three-gluon vertex with the background-gluon momentum $p_1$ again
gives the difference of the two adjacent inverse quantum-gluon
propagators, localizing each term onto a boundary $\Delta_H$ by
Eq.~\eqref{eq:scaled-pinch}.
At internal vertices, these boundary terms cancel against neighboring
insertions and four-gluon contact diagrams already living on
$\Delta_H$.

We now group all contributions to $\cA_L|_{\varepsilon_1\to p_1}$
by the contracted graph $H$.
For each $H$, let $K_{G,e}$ denote the boundary numerator
obtained by cancelling line $e$ in a diagram $G$ with
$G/e=H$, and let $C_H$ denote the numerator of the
contact diagrams already living on $\Delta_H$.
For Abelian gauge bosons and for color-singlet processes with
up to two external gluons (such as $gg\to HH$ and
$gg\to HHH$), absorbing the color and symmetry factors
into these numerators gives the local algebraic
cancellation
\begin{equation}
  C_H+\sum_{G/e=H}K_{G,e}=0
  \label{eq:local-ward}
\end{equation}
on each boundary $\Delta_H$.
Since every contribution to a given $H$ enters the
same $\widehat{\cG}_H$ on $\Delta_H$, linearity and
Eq.~\eqref{eq:scaled-pinch} yield
\begin{equation}
  \cA_L\big|_{\varepsilon_1\to p_1}
  =\sum_H\!\int_{\Delta_H}\!\dd\mu_H\,
  \widehat{\cG}_H
  \Big[C_H+\!\sum_{\mathclap{G/e=H}}\!K_{G,e}\Big]
  =0.
  \label{eq:global-ward}
\end{equation}
Amplitudes with three or more external colored legs are
discussed in Appendix~\ref{app:ward}.
Gauge invariance is thus realized by local numerator
cancellations on the boundaries of $\cX_L$.

\emph{Ultraviolet renormalization and infrared structure.}---
The Schwinger parametrization also incorporates
the ultraviolet and infrared structures of scattering amplitudes.
Ultraviolet divergences come from large loop momenta,
where all Schwinger parameters of a subgraph $\gamma$ approach zero.
In this limit, the subgraph contracts to a local interaction
in $G/\gamma$, providing a direct relation between the
ultraviolet divergence and its counterterm.
Unlike the contractions considered in the Ward identities,
such contractions reduce the number of loops.

Scaling the parameters of $\gamma$ as $t_e=\rho\,\hat{t}_e$ isolates
this ultraviolet limit at $\rho\to 0$.
Combining the integration measure with the Gaussian loop-momentum
scaling yields
\begin{equation}
 \dd\rho\,
 \rho^{-\omega_{\mathrm{UV}}(\gamma)/2-1},
 \label{eq:uv-scaling}
\end{equation}
where $\omega_{\mathrm{UV}}(\gamma)$ is the superficial
degree of divergence of $\gamma$.
The overall divergence ($\gamma=G$) resides in the total-scale limit
$\tau\to 0$ at finite $\alpha_e$, whereas proper divergent subgraphs
($\gamma\subsetneq G$) localize onto boundary faces and corners of
$\Delta_G$ where their simplex coordinates $\alpha_e=t_e/\tau$ vanish.
Nested subgraphs shrink at hierarchically smaller scales and disjoint
subgraphs shrink independently, reproducing the reduced diagrams and
counterterms of the BPHZ forest formula~\cite{Zimmermann:1969jj} in the
corner and boundary geometry of the Schwinger simplices.

Infrared singularities, in contrast, come from nearly
on-shell particles at large $t_e$.
When some Schwinger parameters become much
larger than others, the simplex coordinates of the latter
approach zero. Infrared singularities can therefore also
appear on the boundaries of the simplex.

Consider, for example, the massless Sudakov triangle
with $p_1^2=p_2^2=0$ and $(p_1+p_2)^2=s$, where line~$1$
connects the vertices carrying $p_1$ and $p_2$.
One finds
\begin{equation}
 \Phi_{\mathrm{tri}}(\alpha)=-s\,\alpha_2\alpha_3.
 \label{eq:ir-triangle}
\end{equation}
In $D=4-2\epsilon$ dimensions, integrating over $\tau$
gives a factor proportional to
$(\alpha_2\alpha_3)^{-1-\epsilon}$.
The two collinear singularities appear at $\alpha_2=0$
and $\alpha_3=0$, while their intersection
($\alpha_2=\alpha_3=0$, where $t_1\gg t_2,t_3$)
corresponds to the soft region. The overlap of these two singular
regions gives rise to the double pole $1/\epsilon^2$.

In the soft limit, contributions from different diagrams
can take the same form in Schwinger parameters~\cite{Figueiredo:2025txe}.
Since infrared singularities have a universal
structure~\cite{Catani:1998bh}, their subtraction could
also be organized locally on the boundaries of $\cX_L$,
in analogy with local subtraction in momentum
space~\cite{Anastasiou:2018rib,
Anastasiou:2020sdt,Anastasiou:2022eym}.

\section*{Physical Thresholds and Causality}

The representation developed above allows the amplitude
to be calculated directly from the Feynman diagrams.
To perform the calculation in the physical region,
however, the singularities associated with physical
thresholds must also be taken into account.
After integrating out the loop momenta and $\tau$,
the Feynman prescription is retained in
factors of the form
\begin{equation}
 [\Phi_G(\alpha)-\ii 0]^\kappa,
 \label{eq:threshold-i0}
\end{equation}
where $\kappa$ depends on the diagram and its numerator.
Above threshold, $\Phi_G$ vanishes inside $\Delta_G$.
By deforming the integration contours into the region
where $\operatorname{Im}\Phi_G<0$ near $\Phi_G=0$,
the amplitude can be calculated directly in the physical
region without analytic continuation of the integrated results.
It must also agree on shared boundaries, so that the
cancellations there still hold point by point.

To construct such a deformation, we first need to know
how $\Phi_G$ changes when each $\alpha_e$ is varied.
From Eq.~\eqref{eq:complete-square}, one finds
\begin{equation}
 \frac{\partial\Phi_G}{\partial\alpha_e}
 =-D_e(\ell^*)=-\big[q_e(\ell^*)^2-m_e^2\big].
 \label{eq:phi-gradient}
\end{equation}
The change in $\Phi_G$ is thus directly related to
how far the corresponding internal line is off shell.

To give $\Phi_G$ a negative imaginary part, each
$\alpha_e$ can be shifted along the negative imaginary
direction of $\partial_{\alpha_e}\Phi_G$.
However, such a shift can move a point away from
the boundary to which it belongs.
Both requirements can be accommodated by defining
the deformation as
\begin{equation}
 \tilde{\alpha}_e=
 \frac{\alpha_e\exp(-\ii\eta\,\partial_{\alpha_e}\Phi_G)}
 {\sum_f\alpha_f\exp(-\ii\eta\,\partial_{\alpha_f}\Phi_G)},
 \label{eq:simplex-contour}
\end{equation}
where $\eta>0$.
This deformation preserves $\sum_e\alpha_e=1$
and keeps vanishing parameters at zero.
On a shared boundary $\alpha_e=0$, Eq.~\eqref{eq:simplex-contour}
involves only $\partial_{\alpha_f}\Phi_G$ with $f\neq e$, which coincide
with those of the contracted graph.
All diagrams sharing the boundary are thus deformed identically.

Using Eq.~\eqref{eq:phi-gradient} and the relation
$\sum_e\alpha_e D_e(\ell^*)=-\Phi_G$,
the imaginary part of $\Phi_G(\tilde{\alpha})$ at $\Phi_G=0$
can be written as (Appendix~\ref{app:contour})
\begin{equation}
 \operatorname{Im}\Phi_G(\tilde{\alpha})
 =-\eta\sum_e\alpha_e D_e(\ell^*)^2+\cO(\eta^2).
 \label{eq:causal-condition}
\end{equation}
The leading term is strictly negative unless
$D_e(\ell^*)=0$ for every line with $\alpha_e\ne0$.
The deformation thus satisfies the Feynman prescription
except when all internal lines with nonzero Schwinger parameters
are simultaneously on shell.
Together with Eq.~\eqref{eq:stationary-momenta},
these on-shell conditions are the Landau
equations~\cite{Landau:1959fi}. The contour is thus
obstructed only where the diagram describes a classical
process of on-shell particles.

The Feynman prescription thus defines
a boundary-preserving contour deformation across $\cX_L$.

\section*{Physical Applications}

Adding external legs or nonplanar topologies increases the number of
diagrams, while Gaussian integration stays governed by the same
$L\times L$ matrix~$M$ and Wick contractions, introducing no new
integral families or reduction systems.
Each diagram becomes an integral over its simplex $\Delta_G$ evaluated
numerically along a causal contour.
We apply this representation to Higgs-pair and triple-Higgs
production in gluon fusion with exact top-quark and Higgs
masses, organizing the amplitudes by powers of the top Yukawa
coupling $g_t$ and the Higgs self-couplings $\lambda_3$ and
$\lambda_4$ into gauge-invariant sectors that require no ultraviolet
counterterms (see the Supplemental Material for the Lagrangian,
conventions, and numerical implementation).

\emph{Higgs-pair production.}---
We first consider $gg\to HH$, for which published
one- and two-loop results are
available~\cite{Glover:1987nx,Heinrich:2024dnz,Bhattacharya:2025wnr}.
The two-loop contributions involve both planar and
nonplanar diagrams with massive propagators.
Direct integration in Schwinger-parameter space reproduces the
published helicity form factors $F_1^{(L)}$ and $F_2^{(L)}$ to
sub-percent accuracy (Table~\ref{tab:gghh}), with runtimes of seconds
on a single CPU core.

\begin{table*}
\caption{Comparison of coupling-stripped helicity form
factors for $gg\to HH$ with published
results~\cite{Glover:1987nx,Heinrich:2024dnz}.
The kinematic point and normalization conventions are
given in the Supplemental Material.}
\label{tab:gghh}
\begin{ruledtabular}
\footnotesize
\renewcommand{\arraystretch}{1.2}
\begin{tabular}{llccc}
Sector & Form factor & This work & Benchmark & Rel.\ Diff. \\
\hline
$L=1$, $g_t^2$
& $F_1^{(0)}$
& $(3.6609+3.1113\,\ii)\times10^{-2}$
& $(3.6609+3.1113\,\ii)\times10^{-2}$
& $3.0\times10^{-15}$ \\
$L=2$, $\lambda_4g_t^2$
& $F_1^{(1)}$
& $(1.471(2)-3.144(2)\,\ii)\times10^{-4}$
& $(1.470-3.147\,\ii)\times10^{-4}$
& $8.3\times10^{-4}$ \\
$L=2$, $\lambda_3^2g_t^2$
& $F_1^{(1)}$
& $(-3.009(10)+1.365(7)\,\ii)\times10^{-4}$
& $(-3.004+1.362\,\ii)\times10^{-4}$
& $1.7\times10^{-3}$ \\
$L=2$, $\lambda_3^2g_t^2$
& $F_2^{(1)}$
& $(-1.10(3)+4.82(4)\,\ii)\times10^{-6}$
& $(-1.07+4.83\,\ii)\times10^{-6}$
& $6.1\times10^{-3}$ \\
$L=2$, $\lambda_3g_t^3$
& $F_2^{(1)}$
& $(5.93(2)+6.54(4)\,\ii)\times10^{-5}$
& $(5.95+6.55\,\ii)\times10^{-5}$
& $1.5\times10^{-3}$ \\
\end{tabular}
\end{ruledtabular}
\end{table*}

\emph{Triple-Higgs production.}---
We then consider triple-Higgs production in gluon fusion,
\begin{equation}
  g(p_1)+g(p_2)\to H(p_3)+H(p_4)+H(p_5),
\end{equation}
which is sensitive to both the trilinear and quartic
Higgs self-couplings.
Since $3m_H>2m_t$, top-quark pairs can be produced on shell
everywhere in the physical region, so the expansion in $1/m_t$
fails.
The calculation with exact mass dependence involves
massive planar and nonplanar five-point diagrams
at two loops.

The complete one-loop amplitude was recently obtained
analytically~\cite{Campbell:2025llb}.
Here we calculate both the complete one-loop amplitude and the two-loop
contributions proportional to $g_t^3\lambda_4$ and
$g_t^3\lambda_3^2$ using the same construction as for Higgs-pair
production, including diagrams with Higgs splittings while excluding
factorized $gg\to H^*\to HHH$ topologies.
Projecting onto external gluon polarizations defines the helicity
amplitudes
\begin{equation}
  \widehat{\mathcal{M}}^{h_1h_2}
  =
  \varepsilon_{h_1,\mu_1}(p_1)
  \varepsilon_{h_2,\mu_2}(p_2)
  \widehat{\mathcal{M}}^{\mu_1\mu_2},
\end{equation}
with $\delta_{a_1a_2}$ and
$g_s^2g_t^a\lambda_3^b\lambda_4^c/(16\pi^2)^L$ factored out.
Table~\ref{tab:gghhh} reports the equal-helicity component
$\widehat{\mathcal{M}}^{++}$ at a physical phase-space point with
$\sqrt{s}=3m_t\approx519\,\mathrm{GeV}$, where $s=(p_1+p_2)^2$ and the
one-loop entry sums the four coupling sectors at
$g_t=\lambda_3/m_t=\lambda_4=1$ with $m_t=1$.

\begin{table*}
\caption{Coupling-stripped equal-helicity amplitudes
for $gg\to HHH$ at a physical point with
$\sqrt{s}=3m_t$.
The relative Ward residuals and $\Delta_\eta$ measure gauge
invariance and the dependence on the contour scale $\eta$ of
the Supplemental Material, respectively, with
$(\eta_{\mathrm{ref}},\eta_{\mathrm{alt}})=(0.80,1.05)$
at $L=1$ and $(1.00,0.75)$ at $L=2$.
Runtimes are measured on ten CPU threads of a personal
laptop.}
\label{tab:gghhh}
\begin{ruledtabular}
\footnotesize
\renewcommand{\arraystretch}{1.3}
\begin{tabular}{lccccc}
Sector & Diagrams & $\widehat{\mathcal{M}}^{++}$
& Ward residuals $(p_1,p_2)$ & $\Delta_\eta$ & Runtime \\
\hline
$L=1$, total
& $50$
& $8.650-14.463\,\ii$
& $2.0\times10^{-9},\;1.4\times10^{-9}$
& $2.5\times10^{-8}$
& $91\,\mathrm{s}$ \\
$L=2$, $g_t^3\lambda_4$
& $36$
& $-71.82+19.37\,\ii$
& $3.3\times10^{-6},\;4.2\times10^{-6}$
& $7.7\times10^{-6}$
& $180\,\mathrm{s}$ \\
$L=2$, $g_t^3\lambda_3^2$
& $144$
& $87.82+45.56\,\ii$
& $1.5\times10^{-5},\;1.4\times10^{-5}$
& $5.8\times10^{-5}$
& $1002\,\mathrm{s}$ \\
\end{tabular}
\end{ruledtabular}
\end{table*}

The results in Table~\ref{tab:gghhh} are checked
against the Ward identities, the independence of
the integration contour, and the heavy-top
limit~\cite{deFlorian:2019app}.
The complete amplitude tensors, details of these
checks, and standalone C++ code are provided in
the Supplemental Material and accompanying ancillary files.

\section*{Summary and Outlook}

In Schwinger's parametrization, loop momenta of any tensor rank are integrated
out directly, and contracting internal lines unites all Feynman diagrams
on the single space $\cX_L$.
Gauge cancellations, ultraviolet and infrared limits, and
boundary-preserving causal contours become local geometric properties of
$\cX_L$, eliminating the reduction to individual master integrals.
Complete massive two-loop amplitudes for Higgs-pair and triple-Higgs
production are thus evaluated directly in the physical region in seconds
and minutes, respectively, on a personal laptop.

This formulation brings complete amplitudes in general quantum field
theories---without supersymmetry or planarity---into a single geometric
framework governing gauge invariance, singularities, and causality.
For collider phenomenology, eliminating new integral families and
reduction systems, together with local boundary subtractions on $\cX_L$,
opens a direct path to precision multiloop predictions.

Much of the complexity encountered in multiloop
calculations originates from the representation
of scattering amplitudes rather than from the amplitudes
themselves.
Rather than reconstructing simplicity from complexity,
we should seek a formulation in which simplicity is
never lost.

\section*{Acknowledgments}

We thank Xiyuan Gao and Mingming Long for discussion. Yingxuan Xu is supported by the Deutsche Forschungsgemeinschaft (DFG, German
Research Foundation) under grant 396021762---TRR~257.

\section*{AI Use Disclosure}

During this work, the author used Claude Opus 5.5 (Anthropic) and GLM-5.3 (Zhipu AI) to assist with coding, refactoring, and debugging of the numerical and symbolic software. The author designed the mathematical framework and algorithms, directed all implementation tasks, independently verified the code and numerical results, and takes full responsibility for the content of the manuscript.

\appendix
\setcounter{secnumdepth}{1}

\section{Gaussian Density and Wick Contractions in Schwinger Parameters}
\label{app:wick}

Consider an $L$-loop diagram $G$ with $E_G$ internal lines.  Each line $e$
carries a momentum $q_e(\ell)=\sum_{a=1}^L c_{ea}\ell_a+k_e$, where $k_e$ is a
linear combination of external momenta and $c_{ea}\in\{0,\pm 1\}$ records which
loop momenta flow through line $e$.  Each loop integration is normalized with
the measure $\int\mu^{2\epsilon}\,\dd^D\ell_a/(\ii\pi^{D/2})$ ($D=4-2\epsilon$).
Writing $t_e=\tau\alpha_e$ with
$\tau=\sum_{e=1}^{E_G}t_e$, the quantities in Eq.~\eqref{eq:complete-square}
scale homogeneously as $M(t)=\tau M(\alpha)$, $\ell_a^*(t)=\ell_a^*(\alpha)$,
and $\Phi_G(t)=\tau\Phi_G(\alpha)$, where
\begin{equation}
 M_{ab}(\alpha)=\sum_{e=1}^{E_G}\alpha_e c_{ea}c_{eb},
 \qquad
 B_a(\alpha)=\sum_{e=1}^{E_G}\alpha_e c_{ea}k_e.
\end{equation}
Completing the square gives the shifted loop momenta $\ell_a^*$, the
determinant $U_G$ arising from Gaussian integration, and $\Phi_G$
governing the remaining parameter integral:
\begin{align}
 \ell_a^*(\alpha)&=-\sum_{b=1}^L (M^{-1})_{ab}B_b(\alpha),
 \qquad
 U_G(\alpha)=\det M(\alpha), \nonumber\\
 \Phi_G(\alpha)&=-\sum_{e=1}^{E_G}\alpha_e\big[q_e(\ell^*(\alpha))^2-m_e^2\big].
\end{align}

To evaluate the loop integral without expanding the numerator $\cN_G(\ell)$, we
shift $\ell_a=\ell_a^*(\alpha)+\xi_a$.  The Gaussian integral over the
fluctuations $\xi_a$ pairs factors of $\xi$ with $\tau^{-1}M(\alpha)^{-1}$ by
Wick's theorem; each Wick contraction introduces an additional inverse power of
$\tau$, and the integral over $\tau$ gives a Gamma function.  For a numerator
of polynomial degree $R$ in the loop momenta, the resulting simplex density in
Eq.~\eqref{eq:AL-simplex} is
\begin{align}
 \widehat{\cG}_G[\cN_G](\alpha)
 ={}&(-1)^{E_G}\mu^{2L\epsilon}\,U_G(\alpha)^{-D/2} \nonumber\\
 &\times\sum_{k=0}^{\lfloor R/2\rfloor}\Gamma\!\left(E_G-\frac{LD}{2}-k\right)
 W_{k,G}[\cN_G](\alpha) \nonumber\\
 &\times[\Phi_G(\alpha)-\ii 0]^{\frac{LD}{2}+k-E_G}.
 \label{eq:wick-density}
\end{align}
Here the $k$-th Wick contraction term is obtained directly by acting with $k$
pairwise derivatives on the unexpanded numerator:
\begin{align}
 W_{k,G}[\cN_G](\alpha)
 ={}&\frac{(-1/4)^k}{k!}
 \left[\sum_{a,b=1}^L (M^{-1})_{ab}(\alpha)\,
 \frac{\partial}{\partial\xi_a}\!\cdot\!\frac{\partial}{\partial\xi_b}\right]^k
 \nonumber\\
 &\times\cN_G(\ell^*(\alpha)+\xi)\bigg|_{\xi=0}.
\end{align}
The Wick contractions can thus be performed directly on the original numerator,
without first decomposing it into scalar integrals.

\section{Boundary Identities in Dimensional Regularization}
\label{app:ward}

\paragraph*{Cancellation of a propagator.}
We first establish Eq.~\eqref{eq:scaled-pinch} in
dimensional regularization, where the integrand need not
be finite on the boundary $\alpha_e=0$.
To this end, we assign a complex power $\nu_f$ to each
propagator.
This representation is obtained by replacing
$(-1)^{E_G}$ by $\ee^{-\ii\pi\sum_f\nu_f}$ and $E_G$ by
$\sum_f\nu_f$ in Eq.~\eqref{eq:wick-density}, and introducing
the weight
\begin{equation}
 w_{\bm\nu}(\alpha)
 =\prod_{f=1}^{E_G}
 \frac{\alpha_f^{\nu_f-1}}{\Gamma(\nu_f)}
\end{equation}
in the simplex measure.

Multiplying the integrand by $D_e+\ii\delta$, with
$\delta>0$, shifts $\nu_e$ to $\nu_e-1$.
For a numerator of degree $R$ in the loop momenta,
choosing $\delta>0$, $\operatorname{Re}\nu_f>1$ ($f\neq e$),
and $\operatorname{Re}D<-2\lfloor R/2\rfloor$ provides a
common domain of absolute convergence: $|\Phi_G-\ii\delta|\ge\delta>0$
keeps $\Phi_G-\ii\delta$ separated from zero across $\Delta_G$, $\operatorname{Re}D$
regulates all loop-containing subgraphs against $U_G^{-D/2}$
and up to $\lfloor R/2\rfloor$ Wick contractions, and
$\operatorname{Re}\nu_f>1$ renders all remaining boundary
faces integrable as $\nu_e\to 1^+$.
Writing $\rho=\nu_e-1$, we use the distributional identity
\begin{equation}
 \lim_{\rho\to0^+}
 \frac{\alpha_e^{\rho-1}}{\Gamma(\rho)}
 =\delta(\alpha_e).
\end{equation}
The cancellation of propagator $e$ thus restricts the
integration to the boundary $\alpha_e=0$.
On a loop-preserving contraction face, $M$, $\ell^*$,
and $\Phi_G$ reduce to those of $H=G/e$ while the
propagator count drops by one, giving
Eq.~\eqref{eq:scaled-pinch}.
Analytically continuing the remaining propagator powers
and $D$ to $\nu_f=1$ and $D=4-2\epsilon$, respectively,
and taking $\delta\to0^+$ establishes the identity
in dimensional regularization.

If line $e$ starts and ends at the same vertex,
its removal leaves a loop momentum with no remaining
propagator.
The corresponding scaleless integral vanishes in
dimensional regularization.

For the fermionic Ward identity, the causal prescription
can be retained explicitly by writing
\begin{align}
 (\gamma\cdot q_++m)&\gamma\cdot p_1
 (\gamma\cdot q_-+m)
 \nonumber\\
 ={}&(D_++\ii\delta)(\gamma\cdot q_-+m)
 \nonumber\\
 &-(\gamma\cdot q_++m)(D_-+\ii\delta)
 \nonumber\\
 &+\ii\delta\,\gamma\cdot p_1,
\end{align}
where $p_1=q_+-q_-$ and $D_\pm=q_\pm^2-m^2$.
The last term vanishes as $\delta\to0^+$ in the
domain of convergence, and the identity is extended
to dimensional regularization by analytic continuation.

\paragraph*{Symmetry factors.}
Diagrams that contract to the same graph $H$ can have
different symmetry factors $S_G=|\mathrm{Aut}(G)|$.
Their relative weights can be determined from the
automorphism groups of the original and contracted
graphs, with the external leg labels, particle species,
and vertex types preserved.

Consider an internal line $e$ connecting two distinct
vertices $u$ and $v$ of $G$.
Contracting $e$ merges $u$ and $v$ into a vertex $v_e$
of $H=G/e$.
The contraction defines an unordered partition
$\pi_e=\{E_u,E_v\}$ of the half-edges attached to $v_e$,
where $E_u$ and $E_v$ contain the half-edges originally
attached to $u$ and $v$, respectively.
Together with the type of the contracted line, this
partition specifies how $H$ is expanded back to $G$.

An automorphism of $G$ that preserves $e$ corresponds
to an automorphism of $H$ that preserves $v_e$ and
the contraction channel $\pi_e$.
Denoting the corresponding orbit sizes by $n_G(e)$
and $n_H(v_e,\pi_e)$, the orbit--stabilizer relation gives
\begin{equation}
 \frac{S_G}{n_G(e)}
 =
 \frac{S_H}{n_H(v_e,\pi_e)},
\end{equation}
or equivalently,
\begin{equation}
 \frac{n_G(e)}{S_G}
 =
 \frac{n_H(v_e,\pi_e)}{S_H}.
\end{equation}
Thus, summing over equivalent contractions in $G$
is equivalent to summing over the corresponding
contraction channels in $H$, each with weight $1/S_H$.
The contributions to a common boundary can therefore
be combined with consistent symmetry factors.

\paragraph*{Local Yang--Mills cancellation.}
Consider a three-gluon vertex and the three diagrams
obtained by attaching an external background gluon
with momentum $p$ and color $a$ to its adjacent
quantum gluon lines.
In the background-field Feynman gauge (with all vertex
momenta incoming, quantum gluon propagator
$-\ii\delta^{bc}g_{\alpha\beta}/(q^2+\ii 0)$, and cubic
vertex $g f^{b_1 b_2 b_3}V^{\nu_1\nu_2\nu_3}$ from
$D_\mu=\partial_\mu-\ii g T^a A_\mu^a$), the gauge-fixing
term $-\frac{1}{2}(D_\mu[B]Q^\mu)^2$ adds
$g f^{ab_i c}[q_i^\alpha g^{\mu\beta}+(q_i+p)^\beta g^{\mu\alpha}]$
to the $B_\mu^a(p)Q_\alpha^{b_i}(q_i)Q_\beta^c(-q_i-p)$
vertex, cancelling all longitudinal $q_i^\alpha,p^\alpha$
terms upon contraction with $p_\mu$ to give
\begin{equation}
 g f^{ab_i c}g^{\alpha\beta}
 \big[(q_i+p)^2-q_i^2\big].
\end{equation}
The two terms cancel the propagators on either side
of the insertion.
The contractions towards the three-gluon vertex
produce the same graph $H$, while those at the
opposite ends of the lines contribute to the
cancellations at neighboring vertices.

Denote the momenta, colors, and Lorentz indices of
the three remaining gluon lines by $q_i$, $b_i$,
and $\nu_i$, respectively, with
$q_1+q_2+q_3+p=0$.
The color factors are
\begin{equation}
 c_1=f^{ab_1c}f^{cb_2b_3},
\end{equation}
with $c_2$ and $c_3$ obtained by cyclic permutations
of $(1,2,3)$.
They satisfy the Jacobi identity
\begin{equation}
 c_1+c_2+c_3=0.
\end{equation}

The Lorentz structure of the three-gluon vertex is
\begin{equation}
 V^{\nu_1\nu_2\nu_3}(q_1,q_2,q_3)
 =
 g^{\nu_1\nu_2}(q_1-q_2)^{\nu_3}
 +\text{cyclic}.
\end{equation}
Factoring out the common symmetry weight $1/S_H$ of the
contraction channel, cancelling the propagator adjacent
to the three-gluon vertex on line~$1$ leaves
\begin{equation}
 K_1=-\ii g^2 c_1 V(q_1+p,q_2,q_3),
\end{equation}
where the Lorentz indices are suppressed.
Since $V$ is linear in the momenta, one has
\begin{equation}
 V(q_1+p,q_2,q_3)
 =V(q_1,q_2,q_3)+T_1(p),
\end{equation}
where
\begin{equation}
 T_1^{\nu_1\nu_2\nu_3}(p)
 =
 g^{\nu_1\nu_2}p^{\nu_3}
 -g^{\nu_3\nu_1}p^{\nu_2}.
\end{equation}
The sum over the three insertions then gives
\begin{equation}
 \sum_{i=1}^3 K_i
 =-\ii g^2\left[
 V(q_1,q_2,q_3)\sum_{i=1}^3 c_i
 +\sum_{i=1}^3 c_i T_i(p)
 \right],
\end{equation}
where $T_2$ and $T_3$ are defined by cyclic permutations.
The first term vanishes by the Jacobi identity.
Because the background-field gauge-fixing term
$-\frac{1}{2}(D_\mu[B]Q^\mu)^2$ is quadratic in $Q$,
it does not modify the single-background four-gluon
vertex, whose contraction with $p_\mu$ cancels the
second term:
\begin{equation}
 C_H=\ii g^2\sum_{i=1}^3 c_i T_i(p).
\end{equation}
Since all four contributions enter the same
$\widehat{\cG}_H$ on $\Delta_H$, their numerators combine
directly on $\Delta_H$:
\begin{equation}
 C_H+K_1+K_2+K_3=0.
\end{equation}

For insertions on the lines adjacent to a four-gluon
vertex, no momentum-dependent remainder is generated,
since the four-gluon vertex is independent of the
momenta.
The sum over the four insertions vanishes by the
invariance of its color tensor under the adjoint
action of the gauge group.
The corresponding cancellations at ghost and matter
vertices follow from their gauge identities, including
the contact interactions where present.

The contributions at internal vertices can thus be grouped
according to their contracted graphs $H$, giving the local
Ward identity in Eq.~\eqref{eq:local-ward}.
When the amplitude carries at most two external gluons
and color-singlet external states, commutators of the two
external color generators vanish under the color trace, so
Eq.~\eqref{eq:local-ward} holds on every boundary
$\Delta_H$.
With three or more external colored legs, collapsing
$B_1(p_1,a_1)$ onto another external colored vertex $j$
(including the modified $B_1 B_j Q Q$ contact vertex) leaves
on $\Delta_H$ the standard inhomogeneous background-field
Ward shift proportional to $f^{a_1 a_j c}$~\cite{Abbott:1980hw}.
Combining this shift with the one-particle-reducible diagram
where $B_1$ and leg $j$ merge at an external three-gluon
vertex cancels the inhomogeneous term, and the remaining
longitudinal piece contracts via Eq.~\eqref{eq:scaled-pinch}
onto codimension-two boundaries of $\cX_L$.

\section{Boundary-Preserving Causal Contour}
\label{app:contour}

Here we verify the gradient $\partial_{\alpha_e}\Phi_G$, boundary matching, and causal sign of the
contour deformation in Eqs.~\eqref{eq:phi-gradient}--\eqref{eq:causal-condition}.
Because the Gaussian saddle $\ell_a^*(\alpha)$ obeys
$\sum_e \alpha_e c_{ea}q_e(\ell^*)=0$, the implicit derivative of
$\Phi_G(\alpha)=-\sum_e \alpha_e D_e(\ell^*)$ with respect to $\ell_a^*$
vanishes identically.  Differentiating $\Phi_G(\alpha)$ therefore acts only on
its explicit $\alpha_e$ prefactor, establishing Eq.~\eqref{eq:phi-gradient}
together with Euler's homogeneity relation,
\begin{equation}
 \sum_{e=1}^{E_G}\alpha_e\frac{\partial\Phi_G}{\partial\alpha_e}
 =\Phi_G(\alpha).
 \label{eq:euler-phi}
\end{equation}

On any face $\alpha_e=0$ corresponding to a loop-preserving contraction
$H=G/e$, Eq.~\eqref{eq:simplex-contour} sets $\tilde{\alpha}_e=0$ while keeping
$\sum_f\tilde{\alpha}_f=1$.  Since $\Phi_G|_{\alpha_e=0}=\Phi_H$ and the
remaining derivatives $\partial_{\alpha_f}\Phi_G|_{\alpha_e=0}$ ($f\neq e$)
coincide with $\partial_{\alpha_f}\Phi_H$, restricting
Eq.~\eqref{eq:simplex-contour} to $\alpha_e=0$ reproduces identically the
deformed contour of $H$, preserving all boundary cancellations in $\cX_L$.

To establish the causal sign, we expand Eq.~\eqref{eq:simplex-contour} to first
order in $\eta>0$ using Eq.~\eqref{eq:euler-phi}:
\begin{equation}
 \tilde{\alpha}_e
 =\alpha_e\Big[1-\ii\eta\big(\partial_{\alpha_e}\Phi_G-\Phi_G\big)\Big]
 +\cO(\eta^2).
\end{equation}
Substituting this expansion into $\Phi_G(\tilde{\alpha})$ and again applying
Eq.~\eqref{eq:euler-phi} gives
\begin{equation}
 \Phi_G(\tilde{\alpha})
 =\Phi_G(\alpha)
 -\ii\eta\sum_{e=1}^{E_G}\alpha_e
 \big(\partial_{\alpha_e}\Phi_G-\Phi_G\big)^2
 +\cO(\eta^2).
 \label{eq:phi-variance}
\end{equation}
The coefficient of $-\ii\eta$ is a weighted variance of $\partial_{\alpha_e}\Phi_G$
on $\Delta_G$ and is therefore nonnegative.  Restricting
Eq.~\eqref{eq:phi-variance} to the threshold surface $\Phi_G(\alpha)=0$ and
substituting Eq.~\eqref{eq:phi-gradient} yields
Eq.~\eqref{eq:causal-condition}.  For sufficiently small $\eta>0$, the leading
term ensures $\operatorname{Im}\Phi_G(\tilde{\alpha})<0$ everywhere on
$\Phi_G=0$ except where $\alpha_e D_e(\ell^*)=0$ for all $e$; combined with the
saddle equation $\sum_e\alpha_e c_{ea}q_e(\ell^*)=0$, these conditions
reproduce the Landau equations~\cite{Landau:1959fi}.

\renewcommand{\bibfont}{\footnotesize}
\setlength{\bibsep}{0pt}
\bibliography{references}

\clearpage
\onecolumngrid
\makeatletter
\@removefromreset{equation}{section}
\@removefromreset{table}{section}
\@removefromreset{figure}{section}
\makeatother
\setcounter{equation}{0}
\setcounter{figure}{0}
\setcounter{table}{0}
\setcounter{page}{1}
\setcounter{section}{0}
\setcounter{subsection}{0}
\renewcommand{\theequation}{S\arabic{equation}}
\renewcommand{\thetable}{S\arabic{table}}
\renewcommand{\thefigure}{S\arabic{figure}}
\renewcommand{\thepage}{S\arabic{page}}
\renewcommand{\thesection}{\Roman{section}}
\renewcommand{\thesubsection}{\Alph{subsection}}
\renewcommand{\theHequation}{S.\arabic{equation}}
\renewcommand{\theHtable}{S.\arabic{table}}
\renewcommand{\theHfigure}{S.\arabic{figure}}
\renewcommand{\theHsection}{S.\arabic{section}}
\renewcommand{\theHsubsection}{S.\arabic{section}.\arabic{subsection}}
\setcounter{secnumdepth}{2}

\begin{center}
  {\large\bfseries Supplemental Material for ``Compact Multiloop Amplitudes from Schwinger-Parameter Geometry''}\\[0.8em]
  {\normalsize Yingxuan Xu\orcidlink{0000-0001-6135-8864}}\\
  {\small\itshape Institute for Theoretical Physics, KIT, Wolfgang-Gaede-Stra{\ss}e 1, 76131 Karlsruhe, Germany}\\[1.2em]
\end{center}

\section{Model and Conventions}
\label{sec:model}

We evaluate $gg\to HH$ and $gg\to HHH$ in the top-Yukawa and Higgs
self-coupling sector of the Standard Model, without electroweak gauge or
Goldstone bosons.
External gluons $G_\mu^a$, a top quark $t$ of mass $m_t$, and a Higgs boson
$H$ of mass $m_H$ interact through
\begin{equation}
  \mathcal{L}_{\mathrm{int}}
  = g_s\,\bar{t}\gamma^\mu T^a t\,G_\mu^a
    - g_t\,\bar{t}t\,H
    - \frac{\lambda_3}{3!}\,H^3
    - \frac{\lambda_4}{4!}\,H^4.
  \label{eq:lagrangian}
\end{equation}
At tree level in the Standard Model, $g_t = m_t/v$, $\lambda_3 = 3m_H^2/v$,
and $\lambda_4 = 3m_H^2/v^2$, where $v$ is the Higgs vacuum expectation value.
Treating $g_t$, $\lambda_3$, and $\lambda_4$ as independent couplings separates
both processes into individually QCD-gauge-invariant sectors.

We use the metric $g_{\mu\nu} = \mathrm{diag}(+1,-1,-1,-1)$, dimensional
regularization with $D = 4 - 2\epsilon$ and $\mathrm{Tr}(\mathbf{1}) = 4$, and
color generators normalized by
$\mathrm{Tr}(T^{a_1}T^{a_2}) = \frac{1}{2}\delta^{a_1 a_2}$.
In every diagram evaluated below, both external gluons attach to the same
closed top-quark loop, giving the color factor $\frac{1}{2}\delta^{a_1 a_2}$.

Incoming gluons carry momenta $p_1, p_2$ ($p_1^2 = p_2^2 = 0$) and outgoing
Higgs bosons carry $p_j$ ($j\ge 3$, $p_j^2 = m_H^2$).
The scattering amplitude $\cM$ is defined by
\begin{equation}
  S = \mathbf{1}
    + \ii(2\pi)^4\delta^{(4)}\!\left(p_1 + p_2 - \sum_{j\ge 3} p_j\right)\cM,
  \label{eq:smatrix}
\end{equation}
excluding tadpoles and external-leg self-energies.
Each loop momentum is integrated with the measure
\begin{equation}
  \mu^{4-D}\int\frac{\dd^D\ell_a}{(2\pi)^D}
  = \frac{\ii(4\pi)^\epsilon}{16\pi^2}
    \int\frac{\mu^{2\epsilon}\,\dd^D\ell_a}{\ii\pi^{D/2}},
  \label{eq:loop-measure}
\end{equation}
where $\mu$ is the dimensional-regularization scale, matching Appendix~A of
the main Letter without absorbing $\ee^{\epsilon\gamma_E}$.
Combining the standard Feynman rules of Eq.~\eqref{eq:lagrangian} with
Eq.~\eqref{eq:loop-measure} gives an overall prefactor
$(-1)^L(4\pi)^{L\epsilon}/(16\pi^2)^L$ multiplying the loop integrals of
Appendix~A in $\cM$ for any connected $L$-loop diagram with one closed top
loop, reducing to $(-1)^L/(16\pi^2)^L$ for finite amplitudes in $D = 4$.

Helicity amplitudes are given by
$\cM_{a_1 a_2}^{h_1 h_2} = \varepsilon_{h_1,\mu_1}(p_1)\varepsilon_{h_2,\mu_2}(p_2)\cM_{a_1 a_2}^{\mu_1\mu_2}$
with $\varepsilon_{h,\mu} = g_{\mu\alpha}\varepsilon_h^\alpha$.
In the gluon center-of-mass frame with
$p_{1,2} = \frac{\sqrt{s}}{2}(1,0,0,\pm 1)$ and $s = (p_1+p_2)^2$, we choose
\begin{align}
  \varepsilon_+^\mu(p_1) &= \frac{1}{\sqrt{2}}(0,-1,-\ii,0),
  &
  \varepsilon_-^\mu(p_1) &= \frac{1}{\sqrt{2}}(0,+1,-\ii,0),
  \nonumber\\
  \varepsilon_+^\mu(p_2) &= \frac{1}{\sqrt{2}}(0,+1,-\ii,0),
  &
  \varepsilon_-^\mu(p_2) &= \frac{1}{\sqrt{2}}(0,-1,-\ii,0).
  \label{eq:pol-vectors}
\end{align}
Equal helicities ($++,--$) carry zero total helicity along the beam axis, whereas opposite helicities ($+-,-+$) carry total helicity two.
At the benchmark points of Tables~I and~II in the main Letter, we set
$m_t = 1$ and $m_H^2/m_t^2 = 12/23$~\cite{Heinrich:2024dnz}.

\section{Higgs-Pair Production}
\label{sec:gghh}

\subsection{Amplitude and form factors}
\label{subsec:gghh-formfactors}

For $g(p_1,\mu,a_1) + g(p_2,\nu,a_2)\to H(p_3) + H(p_4)$, the Mandelstam
invariants $s = (p_1+p_2)^2$, $t = (p_1-p_3)^2$, and $u = (p_2-p_3)^2$ satisfy
$s + t + u = 2m_H^2$, and the Higgs transverse momentum squared is
$p_T^2 = (ut - m_H^4)/s$.
Parity and gluon gauge invariance decompose the amplitude into two form factors,
\begin{equation}
  \cM_{a_1 a_2}
  = \varepsilon_{1,\mu}(p_1)\,\varepsilon_{2,\nu}(p_2)\,\delta_{a_1 a_2}
    \big(F_1\,T_1^{\mu\nu} + F_2\,T_2^{\mu\nu}\big),
  \label{eq:gghh-decomp}
\end{equation}
where
\begin{align}
  T_1^{\mu\nu} &= g^{\mu\nu} - \frac{p_2^\mu p_1^\nu}{p_1\cdot p_2},
  \nonumber\\
  T_2^{\mu\nu} &= g^{\mu\nu} + \frac{1}{p_T^2(p_1\cdot p_2)}
  \Big[m_H^2\,p_2^\mu p_1^\nu - 2(p_1\cdot p_3)p_2^\mu p_3^\nu
       - 2(p_2\cdot p_3)p_3^\mu p_1^\nu + 2(p_1\cdot p_2)p_3^\mu p_3^\nu\Big].
  \label{eq:gghh-tensors}
\end{align}
In the center-of-mass frame with $p_3$ in the $xz$ plane, $T_1^{\mu\nu}$ and
$T_2^{\mu\nu}$ reduce on the transverse $(x,y)$ subspace to
$\mathrm{diag}(-1,-1)$ and $\mathrm{diag}(+1,-1)$.
Contracting with Eq.~\eqref{eq:pol-vectors} gives
\begin{equation}
  \cM_{a_1 a_2}^{++} = \cM_{a_1 a_2}^{--} = \delta_{a_1 a_2}\,F_1,
  \qquad
  \cM_{a_1 a_2}^{+-} = \cM_{a_1 a_2}^{-+} = \delta_{a_1 a_2}\,F_2.
  \label{eq:gghh-helicity}
\end{equation}
Writing $\cM_{a_1 a_2}^{\mu\nu} = \delta_{a_1 a_2} M^{\mu\nu}$ and evaluating
$M^{\mu\nu}$ on $e_x = (0,1,0,0)$ and $e_y = (0,0,1,0)$ in $D = 4$ yields
$F_1 = -(M^{xx} + M^{yy})/2$ and $F_2 = (M^{xx} - M^{yy})/2$.
Diagrams in which both Higgs bosons couple to the loop only through $p_3 + p_4$
(via an $s$-channel Higgs propagator or a quartic $H^4$ vertex) contribute only
to equal gluon helicities and have $F_2 = 0$.

Following Ref.~\cite{Heinrich:2024dnz}, where $(g_3,g_4) = (\lambda_3,\lambda_4)$,
superscripts $(0)$ and $(1)$ denote one and two loops, and the loop factor
$(16\pi^2)^{-L}$ is included in the coupling-stripped form factors:
\begin{align}
  F_i &= F_i^{(0)} + F_i^{(1)} + \cdots,
  \nonumber\\
  F_i^{(0)} &= g_s^2\big(\lambda_3 g_t\,F_{i,\lambda_3 g_t}^{(0)}
    + g_t^2\,F_{i,g_t^2}^{(0)}\big),
  \nonumber\\
  F_i^{(1)} &= g_s^2\big(\lambda_4 g_t^2\,F_{i,\lambda_4 g_t^2}^{(1)}
    + \lambda_3^2 g_t^2\,F_{i,\lambda_3^2 g_t^2}^{(1)}
    + \lambda_3 g_t^3\,F_{i,\lambda_3 g_t^3}^{(1)} + \cdots\big).
  \label{eq:gghh-strip}
\end{align}

\subsection{Diagram contributions and ultraviolet cancellation}
\label{subsec:gghh-uv}

\paragraph*{Diagram counting.}
Diagrams related by reversing the fermion loop give identical contributions.
Diagrams in which the two gluons merge into a single virtual gluon vanish by
$\mathrm{Tr}(T^c) = 0$.
Table~\ref{tab:gghh-diags} summarizes the diagram sets contributing to Table~I
of the main Letter.

In $g_t^2$ ($L = 1$) and 1PI $\lambda_3^2 g_t^2$ ($L = 2$), the two external
Higgs momenta $p_3$ and $p_4$ distinguish the two Yukawa vertices, so all four
vertices on the top loop are distinct.
There are $(4 - 1)! = 6$ diagrams with symmetry factor $1$.
They form three orientation pairs, two with adjacent gluons and one with
separated gluons, and summing the two orientations cancels the color factor
$1/2$.
In $\lambda_4 g_t^2$, the two internal Higgs lines end on the same quartic
vertex, so the two Yukawa vertices are indistinguishable.
There are $3$ distinct 1PI diagrams with symmetry factor $1$, namely one
orientation pair with adjacent gluons and one diagram with separated gluons
that is mapped to itself under loop reversal.
The overall color factor $1/2$ is therefore retained.
The one-particle-reducible (1PR) $s$-channel diagrams in $\lambda_3^2 g_t^2$
equal $(s - m_H^2)^{-1}F_{1,\lambda_4 g_t^2}^{(1)}$ and contribute only to
$F_1^{(1)}$, while those in $\lambda_3 g_t^3$ vanish in $F_2^{(1)}$.

\begin{table}[!ht]
\caption{Diagram sets for the five $gg\to HH$ entries in Table~I of the main
Letter.}
\label{tab:gghh-diags}
\begin{ruledtabular}
\begin{tabular}{lllll}
Sector & Form factors & 1PI diagrams (top / Higgs lines) & Sym.\ factor & 1PR diagrams \\
\hline
$L = 1$, $g_t^2$ & $F_1^{(0)}$ & $6$ ($4$ top) & $1$ & none \\
$L = 2$, $\lambda_4 g_t^2$ & $F_1^{(1)}$ ($F_2^{(1)} = 0$) & $3$ ($4$ top, $2$ Higgs) & $1$ & none \\
$L = 2$, $\lambda_3^2 g_t^2$ & $F_1^{(1)}$, $F_2^{(1)}$ & $6$ ($4$ top, $3$ Higgs) & $1$ & $3$ ($F_1^{(1)}$ only) \\
$L = 2$, $\lambda_3 g_t^3$ & $F_2^{(1)}$ & $24$ ($5$ top, $2$ Higgs) & $1$ & $14$ (vanish in $F_2^{(1)}$) \\
\end{tabular}
\end{ruledtabular}
\end{table}

\paragraph*{Finiteness and counterterms.}
All internal propagators are massive ($m_t, m_H > 0$), so no soft or collinear
infrared divergences occur.

Denote the superficial degree of divergence of a graph $G$ or a subgraph $G'$
by $\omega_{\mathrm{UV}}(G)$ or $\omega_{\mathrm{UV}}(G')$.
Consider first any two-loop diagram consisting of a closed loop of five
top-quark propagators with two vertices joined by a chain of $n_H \ge 2$
internal Higgs propagators.
The numerator contains at most four powers of loop momenta, since the term of
degree five contains seven $\gamma$ matrices and vanishes under the trace.
Thus
\begin{equation}
  \omega_{\mathrm{UV}}(G) \le 8 + 4 - 2(5 + n_H) = 2 - 2n_H \le -2.
  \label{eq:five-top-overall}
\end{equation}
The closed five-top-line subgraph has $\omega_{\mathrm{UV}} \le 4 + 4 - 10 = -2$.
Each of the other two one-loop subgraphs contains the Higgs chain and $r$ top
propagators ($1 \le r \le 4$), giving
\begin{equation}
  \omega_{\mathrm{UV}}(G') \le 4 + r - 2(r + n_H) = 4 - 2n_H - r \le -r \le -1.
  \label{eq:five-top-sub}
\end{equation}
Every diagram in $F_{2,\lambda_3 g_t^3}^{(1)}$ ($n_H = 2$) is therefore
individually ultraviolet finite in $D = 4$ and produces no $(D - 4)$
contribution.

In the two-loop four-top-line sectors ($\lambda_4 g_t^2$ and 1PI
$\lambda_3^2 g_t^2$), the four-propagator top-quark subloop diverges
logarithmically ($\omega_{\mathrm{UV}} = 0$) in each diagram as $g^{\mu\nu}$,
which gauge invariance forbids in their sum.

Two-loop counterterms could enter only through one-loop counterterm insertions
into the leading triangle ($\lambda_3 g_t$, which has $F_2 = 0$) or box
($g_t^2$).
One-loop renormalizations of $g_s, g_t, m_t$ cannot generate $\lambda_4 g_t^2$
or $\lambda_3^2 g_t^2$ from the box, nor contribute to
$F_{2,\lambda_3 g_t^3}^{(1)}$ from the triangle.
The only remaining candidate is a one-loop $\mathcal{O}(\lambda_3 g_t^2)$
correction to the top-Yukawa vertex inserted into the box or triangle, but
that subgraph (one top and two Higgs propagators) has
$\omega_{\mathrm{UV}} = 4 + 1 - 6 = -1$ and is finite.
All four two-loop form factors in Table~I are therefore ultraviolet finite and
require no ultraviolet counterterms.

\paragraph*{Local ultraviolet cancellation in four dimensions.}
At leading ultraviolet order, external and Higgs-loop momenta are negligible
inside the shrinking top-quark subloop.
For each orientation, the two adjacent-gluon orderings and the single
separated-gluon ordering then collapse onto the same one-loop Higgs graph
($n_H = 2$ bubble for $\lambda_4 g_t^2$, $n_H = 3$ triangle for 1PI
$\lambda_3^2 g_t^2$).
They differ only by the ordering of gluon and Yukawa vertices inside the
top-quark Dirac trace.

To track the short-distance limit where the top-quark loop shrinks and combine
the three orderings in four dimensions without losing any
$\epsilon \times (1/\epsilon)$ contribution, we separate the total
Schwinger-parameter fraction $T_{\mathrm{top}} = \sum_{i=1}^4 \alpha_i \in [0,1]$ of the top-quark
loop from the $n_H$ internal Higgs lines,
\begin{equation}
  \alpha_i = T_{\mathrm{top}}\,\beta_i \quad (i = 1,2,3,4),
  \qquad
  \alpha_{4+j} = (1 - T_{\mathrm{top}})\,\gamma_j \quad (j = 1,\dots,n_H),
  \label{eq:top-radial-coords}
\end{equation}
where $\Delta_d = \{x_0,\dots,x_d \ge 0 : \sum_{j=0}^d x_j = 1\}$ denotes the
standard $d$-simplex, so that $\beta\in\Delta_3$ and $\gamma\in\Delta_{n_H-1}$.
The measure then factorizes as
$\dd^{3+n_H}\alpha = T_{\mathrm{top}}^3(1 - T_{\mathrm{top}})^{n_H-1}\,\dd T_{\mathrm{top}}\,\dd^3\beta\,\dd^{n_H-1}\gamma$.
Routing $\ell_1$ around the closed top-quark loop and $\ell_2$ through the
internal Higgs chain, and denoting by $A$ and $B$ ($A + B = T_{\mathrm{top}}$)
the Schwinger-parameter sums on the two top-quark segments between the Yukawa vertices,
the $2\times 2$ Gaussian matrix of Appendix~A is
\begin{equation}
  M(\alpha)
  = \begin{pmatrix}
      A + B & -B \\
      -B    & B + 1 - T_{\mathrm{top}}
    \end{pmatrix}
  = \begin{pmatrix}
      T_{\mathrm{top}} & -B \\
      -B               & 1 - A
    \end{pmatrix}.
  \label{eq:M-four-top}
\end{equation}
Although $B$ differs across the three vertex orderings, $0 \le A, B \le T_{\mathrm{top}}$
gives the same leading behavior for all three diagrams as $T_{\mathrm{top}}\to 0$,
\begin{equation}
  U_G(\alpha) = T_{\mathrm{top}}\big[1 + \mathcal{O}(T_{\mathrm{top}})\big],
  \qquad
  (M^{-1})_{11}(\alpha) = \frac{1}{T_{\mathrm{top}}} + \mathcal{O}(1),
  \label{eq:utop-scaling}
\end{equation}
while $(M^{-1})_{12} = B/U_G$, $(M^{-1})_{22} = T_{\mathrm{top}}/U_G$, and
$\ell_a^*$ stay finite and $\Phi_G(\alpha)\big|_{T_{\mathrm{top}}=0}$ reduces to
the one-loop Higgs exponent on $\Delta_{n_H-1}$.
Combining the Jacobian factor $T_{\mathrm{top}}^3$, the determinant factor
$U_G^{-D/2} \sim T_{\mathrm{top}}^{-2+\epsilon}$, and $k \in \{0,1,2\}$ Wick
contractions of $\xi_1 = \ell_1 - \ell_1^*$ gives
\begin{equation}
  T_{\mathrm{top}}^3 \times T_{\mathrm{top}}^{-2+\epsilon} \times T_{\mathrm{top}}^{-k}
  = T_{\mathrm{top}}^{1 - k + \epsilon},
  \label{eq:utop-power}
\end{equation}
so only the quartic $\xi_1$ trace with two Wick contractions ($k = 2$) behaves
as $T_{\mathrm{top}}^{-1+\epsilon}$ and diverges at $T_{\mathrm{top}} = 0$.

Every diagram's ultraviolet divergence is therefore proportional to the same
$T_{\mathrm{top}}^{-1+\epsilon}\,\dd T_{\mathrm{top}}$ singularity and the same
reduced one-loop Higgs integral over $\gamma\in\Delta_{n_H-1}$, weighted only by
its contracted quartic $\xi_1$ trace.
Dropping external momenta, $\ell_2$, and $m_t$ inside that quartic trace leaves
\begin{align}
  \mathrm{Tr}\!\big(\gamma^\mu\,(\gamma\cdot\xi_1)\,\gamma^\nu\,(\gamma\cdot\xi_1)\,(\gamma\cdot\xi_1)\,(\gamma\cdot\xi_1)\big)
  &= 4\big[2\xi_1^2\xi_1^\mu\xi_1^\nu - (\xi_1^2)^2 g^{\mu\nu}\big],
  \nonumber\\
  \mathrm{Tr}\!\big(\gamma^\mu\,(\gamma\cdot\xi_1)\,(\gamma\cdot\xi_1)\,\gamma^\nu\,(\gamma\cdot\xi_1)\,(\gamma\cdot\xi_1)\big)
  &= 4(\xi_1^2)^2 g^{\mu\nu}.
  \label{eq:dirac-traces}
\end{align}
Contracting the four $\xi_1$'s via Eq.~(A4) of Appendix~A and expanding
$(M^{-1})_{11}^2 = T_{\mathrm{top}}^{-2} + \mathcal{O}(T_{\mathrm{top}}^{-1})$
gives
\begin{equation}
  W_{2,\mathrm{adj}}^{\mu\nu} = (4 - D^2)\,T_{\mathrm{top}}^{-2}\,g^{\mu\nu} + \mathcal{O}(T_{\mathrm{top}}^{-1}),
  \qquad
  W_{2,\mathrm{sep}}^{\mu\nu} = (D^2 + 2D)\,T_{\mathrm{top}}^{-2}\,g^{\mu\nu} + \mathcal{O}(T_{\mathrm{top}}^{-1}),
  \label{eq:padj-psep}
\end{equation}
which also give the exact $k = 2$ trace in the one-loop $g_t^2$ boxes (where
$M = 1$).
Summing the two adjacent-gluon orderings and one separated-gluon ordering at the
same $T_{\mathrm{top}}$ yields
\begin{equation}
  \big[2(4 - D^2) + (D^2 + 2D)\big]\,g^{\mu\nu}
  = (4 - D)(D + 2)\,g^{\mu\nu}
  = 2\epsilon(6 - 2\epsilon)\,g^{\mu\nu}.
  \label{eq:cyclic-evanescent}
\end{equation}
At $D = 4$, the leading $T_{\mathrm{top}}^{-1}$ singularities cancel locally
($2(-12) + 24 = 0$), rendering the three-diagram sum integrable down to
$T_{\mathrm{top}} = 0$.
In $D = 4 - 2\epsilon$, multiplying Eq.~\eqref{eq:cyclic-evanescent} by
$\int_0^1 T_{\mathrm{top}}^{-1+\epsilon}\,\dd T_{\mathrm{top}} = 1/\epsilon$
(or $\Gamma(\epsilon)$ at one loop) and the $\Delta_3$ volume
$\int_{\Delta_3}\dd^3\beta = 1/6$ leaves a finite boundary remainder,
\begin{equation}
  \lim_{\epsilon\to 0}\left[\frac{1}{\epsilon}\cdot\frac{1}{6}\cdot(4 - D)(D + 2)\,g^{\mu\nu}\right]
  = +2\,g^{\mu\nu}.
  \label{eq:rational-2g}
\end{equation}
This remainder contributes directly at one loop, and at two loops it multiplies
the reduced one-loop scalar Higgs integral over $\gamma\in\Delta_{n_H-1}$.
Including this finite term ensures that the four-dimensional result satisfies
$p_{1\mu}M^{\mu\nu} = 0$.

\paragraph*{Finite four-dimensional representations.}
Let $r = 1,2,3$ label the three cyclic orderings of the four top-loop vertices
for one orientation of the top loop, and let $U_r(\alpha)$, $\Phi_r(\alpha)$,
and $W_{k,r}^{\mu\nu}(\alpha)$ ($k = 0,1,2$) denote the corresponding
functions $U_G$, $\Phi_G$, and sum of $k$-contraction numerator terms of
Appendix~A.
Here and below, $\Phi_r$ is understood with the causal prescription
$\Phi_r - \ii 0$.
Denote the coupling- and color-stripped tensors $M^{\mu\nu}$ in the two
four-top-line sectors by $M_{\lambda_3^2 g_t^2}^{\mathrm{1PI},\mu\nu}$ and
$M_{\lambda_4 g_t^2}^{\mu\nu}$.

In 1PI $\lambda_3^2 g_t^2$ ($7$ internal propagators, symmetry factor $1$),
$\Gamma(7 - D - k) = \Gamma(3 - k + 2\epsilon)$ is finite at $\epsilon = 0$
for all $k\in\{0,1,2\}$, giving
\begin{equation}
  M_{\lambda_3^2 g_t^2}^{\mathrm{1PI},\mu\nu}
  = \frac{1}{(16\pi^2)^2}\left\{
      -\int_{\Delta_6}\dd^6\alpha \sum_{r=1}^3 \frac{1}{U_r(\alpha)^2}\left[
        \frac{2\,W_{0,r}^{\mu\nu}(\alpha)}{\Phi_r(\alpha)^3}
      + \frac{W_{1,r}^{\mu\nu}(\alpha)}{\Phi_r(\alpha)^2}
      + \frac{W_{2,r}^{\mu\nu}(\alpha)}{\Phi_r(\alpha)}
      \right]
      + 2\,g^{\mu\nu} C_H
    \right\},
  \label{eq:g3sqgt2-finite}
\end{equation}
where $C_H$ is the one-loop scalar three-Higgs triangle integral on
$\gamma_1 + \gamma_2 + \gamma_3 = 1$,
\begin{equation}
  C_H = -\int_{\Delta_2}\frac{\dd^2\gamma}{\Phi_H(\gamma) - \ii 0},
  \qquad
  \Phi_H(\gamma) = m_H^2 - m_H^2(\gamma_1\gamma_2 + \gamma_2\gamma_3) - s\,\gamma_1\gamma_3.
  \label{eq:CH-def}
\end{equation}

In $\lambda_4 g_t^2$ ($3$ diagrams, $6$ internal propagators, symmetry factor
$1$), summing the three orderings retains the color factor $1/2$.
Because only two internal Higgs lines remain when the top loop shrinks, the
reduced one-loop graph is a divergent Higgs bubble rather than a finite
triangle, so the $k = 2$ term carries $\Gamma(6 - D - 2) = \Gamma(2\epsilon)$.
Its $1/(2\epsilon)$ pole multiplies both the $T_{\mathrm{top}} > 0$ integral
and the $T_{\mathrm{top}}\to 0$ term
$2\,g^{\mu\nu}\int_0^1\dd\gamma_1\,[m_H^2 - (s + \ii 0)\gamma_1(1 - \gamma_1)]^{-2\epsilon}$,
and cancels in their sum because the full sector is ultraviolet finite.
To obtain a finite four-dimensional integral directly, we subtract the same
three-diagram sum at vanishing external momenta ($p_i = 0$), which vanishes
identically because two zero-momentum gluon insertions on a closed fermion loop
form a total derivative $\partial^2/(\partial\ell_1^\mu\partial\ell_1^\nu)$.
Since $U_r$ and $W_{2,r}^{\mu\nu}$ are independent of the external momenta, the
$p_i = 0$ integrand carries the same $\Gamma(2\epsilon)\,W_{2,r}^{\mu\nu}$ pole,
so subtracting it leaves finite four-dimensional logarithms:
setting $W_{k,r}^{\mathrm{vac},\mu\nu}(\alpha) = W_{k,r}^{\mu\nu}(\alpha)|_{p_i=0}$
and $\Phi_{\mathrm{vac}}(\alpha) = \sum_{e=1}^6 \alpha_e m_e^2$ gives
\begin{equation}
  \Gamma(2\epsilon)\,W_{2,r}^{\mu\nu}
  \Big([\Phi_r - \ii 0]^{-2\epsilon} - \Phi_{\mathrm{vac}}^{-2\epsilon}\Big)
  \;\xrightarrow{\;\epsilon\to 0\;}\;
  -W_{2,r}^{\mu\nu}\ln\frac{\Phi_r - \ii 0}{\Phi_{\mathrm{vac}}},
  \label{eq:g4gt2-log-limit}
\end{equation}
and, in the $T_{\mathrm{top}}\to 0$ term,
\begin{equation}
  2\,g^{\mu\nu}\lim_{\epsilon\to 0}\Gamma(2\epsilon)\int_0^1\dd\gamma_1\,
  \Big(\big[m_H^2 - (s + \ii 0)\gamma_1(1 - \gamma_1)\big]^{-2\epsilon} - (m_H^2)^{-2\epsilon}\Big)
  = 2\,g^{\mu\nu}\!\left[2 + \beta_s\ln\frac{\beta_s - 1}{\beta_s + 1}\right],
  \label{eq:g4gt2-bubble-limit}
\end{equation}
with $\beta_s = \sqrt{1 - 4m_H^2/(s + \ii 0)}$.
The finite four-dimensional tensor is thus
\begin{equation}
  M_{\lambda_4 g_t^2}^{\mu\nu}
  = \frac{1}{2(16\pi^2)^2}\left\{
      \int_{\Delta_5}\dd^5\alpha\,\mathcal{I}_{\lambda_4 g_t^2}^{\mu\nu}(\alpha)
      + 2\,g^{\mu\nu}\!\left[2 + \beta_s\ln\frac{\beta_s - 1}{\beta_s + 1}\right]
    \right\},
  \label{eq:g4gt2-finite}
\end{equation}
where
\begin{equation}
  \mathcal{I}_{\lambda_4 g_t^2}^{\mu\nu}(\alpha)
  = \sum_{r=1}^3\frac{1}{U_r(\alpha)^2}\left[
      \frac{W_{0,r}^{\mu\nu}(\alpha)}{\Phi_r(\alpha)^2}
    + \frac{W_{1,r}^{\mu\nu}(\alpha)}{\Phi_r(\alpha)}
    - \frac{W_{0,r}^{\mathrm{vac},\mu\nu}(\alpha)}{\Phi_{\mathrm{vac}}(\alpha)^2}
    - \frac{W_{1,r}^{\mathrm{vac},\mu\nu}(\alpha)}{\Phi_{\mathrm{vac}}(\alpha)}
    - W_{2,r}^{\mu\nu}(\alpha)\ln\frac{\Phi_r(\alpha)}{\Phi_{\mathrm{vac}}(\alpha)}
  \right].
  \label{eq:g4gt2-bulk}
\end{equation}

\subsection{Benchmark kinematics and numerical results}
\label{subsec:gghh-results}

Table~I of the main Letter is evaluated at the physical point of Table~3 in
Ref.~\cite{Heinrich:2024dnz},
\begin{equation}
  \frac{s}{m_t^2} = \frac{799}{125} = 6.392,
  \qquad
  \frac{t}{m_t^2} = -\frac{519}{500} = -1.038,
  \qquad
  \frac{m_H^2}{m_t^2} = \frac{12}{23},
  \qquad
  \frac{u}{m_t^2} = -\frac{49571}{11500} \approx -4.3105,
  \label{eq:gghh-point}
\end{equation}
which lies above both $2m_H$ and $2m_t$ thresholds ($s > 4m_t^2 > 4m_H^2$).

The one-loop benchmark is taken from Ref.~\cite{Glover:1987nx} and the four
two-loop benchmarks are the $\epsilon^0$ entries of Table~3 in
Ref.~\cite{Heinrich:2024dnz}.
We integrate $F_{1,g_t^2}^{(0)}$ by Gauss--Legendre quadrature on $\Delta_3$.
The two-loop entries are integrated on a single CPU core with eight
independently scrambled Sobol sequences.
For $\lambda_4 g_t^2$ and $\lambda_3^2 g_t^2$, each sequence has $2^{18}$
points, and the two sectors take $9.9\,\mathrm{s}$ combined.
For $\lambda_3 g_t^3$, each sequence has $2^{16}$ points, and the sector takes
$14.1\,\mathrm{s}$.
The calculation requires at most $104\,\mathrm{MiB}$ of memory.
In Table~I, the digit in parentheses gives the sample standard error of the
mean across the eight runs, separately for real and imaginary parts in units of
the last displayed digit, and
$\mathrm{Rel.\ Diff.} = |F_{\mathrm{this\,work}} - F_{\mathrm{ref}}|/|F_{\mathrm{ref}}|$
is computed from the unrounded means.

\section{Triple-Higgs Production}
\label{sec:gghhh}

\subsection{Amplitude and diagram contributions}
\label{subsec:gghhh-diagrams}

For $g(p_1,\mu_1,a_1) + g(p_2,\mu_2,a_2)\to H(p_3) + H(p_4) + H(p_5)$, we
expand the $\mathcal{O}(g_s^2)$ amplitude as
\begin{equation}
  \cM_{a_1 a_2}^{\mu_1\mu_2}(p_1,\dots,p_5)
  = \delta_{a_1 a_2}\sum_{L\ge 1}\frac{g_s^2}{(16\pi^2)^L}
    \sum_{a,b,c} g_t^a\,\lambda_3^b\,\lambda_4^c\;
    \Mhat_{(a,b,c)}^{(L),\mu_1\mu_2}(p_1,\dots,p_5),
  \label{eq:coupling-decomp}
\end{equation}
matching the coupling convention stated after Eq.~(21) of the main Letter, where $(L)$ denotes the loop order,
$(16\pi^2)^{-L}$ is factored out, and $a,b,c$ count the $g_t$, $\lambda_3$,
and $\lambda_4$ vertices.
With $I_t = a + 2$ internal top lines and $2I_H + 3 = a + 3b + 4c$ for the
Higgs lines, Euler's relation $L = I_t + I_H - (a + b + c + 2) + 1$ gives
\begin{equation}
  (a + b) + 2c = 2L + 1 \qquad (a \ge 1).
  \label{eq:euler-sectors}
\end{equation}

At one loop ($L = 1$), we evaluate all four solutions: $(3,0,0)$ ($24$ 1PI
pentagons), $(2,1,0)$ ($18$ 1PR boxes), $(1,2,0)$ ($6$ 1PR triangles), and
$(1,0,1)$ ($2$ 1PR triangles), totaling $50$ diagrams ($25$ orientation pairs).

At two loops ($L = 2$), we evaluate the $\mathcal{O}(g_t^3)$ sectors $(3,0,1)$
and $(3,2,0)$, omitting the separately gauge-invariant diagrams that factorize
into $gg\to H^*(p_1+p_2)$ times the $s$-channel Higgs propagator and
$H^*\to HHH$.
We label the remaining contributions by the superscript $\mathrm{5pt}$.
Fixing all Higgs vertices and internal Higgs connections and summing over all
insertions of the two external gluons onto the top loop (with both
orientations) partitions these diagrams into individually gauge-invariant
subsets of $12$:
\begin{enumerate}
\item \emph{$g_t^3\lambda_4$, $\Mhat_{(3,0,1)}^{(2),\mathrm{5pt}}$ ($36$
  diagrams):}
  Removing the $14$ $s$-channel diagrams leaves $36$ 1PI diagrams ($3$ subsets
  of $12$), each having a five-propagator top loop with two Yukawa vertices
  joined by $2$ internal Higgs propagators.
  When those two Yukawa vertices are adjacent on the top loop (splitting it
  into $4$ and $1$ propagators) the diagram is planar ($18$ diagrams); when
  separated (splitting it into $3$ and $2$ propagators) it is nonplanar ($18$
  diagrams).

\item \emph{$g_t^3\lambda_3^2$, $\Mhat_{(3,2,0)}^{(2),\mathrm{5pt}}$ ($144$
  diagrams):}
  Removing the $48$ $s$-channel diagrams leaves $144$ diagrams ($12$ subsets
  of $12$, split evenly into $72$ planar and $72$ nonplanar): $72$ 1PI
  diagrams with five top and $3$ internal Higgs propagators, and $72$ 1PR
  diagrams consisting of a two-loop $gg\to HH^*$ subdiagram ($5$ top and $2$
  internal Higgs propagators) emitting an external $H^*\to HH$ splitting.
\end{enumerate}

\subsection{Ultraviolet and infrared finiteness}
\label{subsec:gghhh-finiteness}

All loop propagators in $\Mhat_{(3,0,1)}^{(2),\mathrm{5pt}}$ and
$\Mhat_{(3,2,0)}^{(2),\mathrm{5pt}}$ are massive ($m_t, m_H > 0$), and the
tree Higgs propagator in the $72$ 1PR diagrams carries
$s_{ij} = (p_i+p_j)^2 \ge 4m_H^2 > m_H^2$ ($3\le i < j\le 5$).
No infrared or on-shell tree singularities occur.

After removing any external tree Higgs propagator, all $180$ two-loop diagrams
have the structure analyzed in Sec.~\ref{subsec:gghh-uv}, with five top
propagators and $n_H = 2$ or $3$ internal Higgs propagators.
Equations~\eqref{eq:five-top-overall} and~\eqref{eq:five-top-sub} therefore
establish that every diagram is individually ultraviolet finite in $D = 4$
with no $(D - 4)$ contribution.
Neither $\mathrm{5pt}$ sector requires ultraviolet counterterms.
Counterterm insertions into the leading one-loop diagrams ($a + b + 2c = 3$)
in $(1,0,1)$ and $(1,2,0)$ lie in the omitted $s$-channel diagrams, and the
Yukawa-vertex correction in $(2,1,0)$ has $\omega_{\mathrm{UV}} = -1$ and is
finite.

At one loop, the $24$ pentagons ($n = 5$ loop propagators) are individually
finite in $D = 4$.
In the $18$ boxes ($n = 4$) and $8$ triangles ($n = 3$), the term with
$k = n - 2$ Wick contractions gives
$(-1)^n\,\Gamma(\epsilon)\,W_{n-2,G}^{\mu_1\mu_2}(D)\,[\Phi_G(\alpha) - \ii 0]^{-\epsilon}$
on $\Delta_{n-1}$ (Appendix~A Eq.~(A3)), where $W_{n-2,G}^{\mu_1\mu_2}(D)$ is
the $D$-dimensional sum of $(n - 2)$-contraction numerator terms of diagram $G$.
Expanding in $D = 4 - 2\epsilon$, the $1/\epsilon$ pole and $-\gamma_E$ term
of each diagram are proportional to
$(-1)^n\int_{\Delta_{n-1}}\dd^{n-1}\alpha\,W_{n-2,G}^{\mu_1\mu_2}(4)$.
When summed over each gauge-invariant subset with the color, symmetry, and
external tree-propagator factors included, these poles cancel numerically to
below $10^{-13}$, as required by gauge invariance.
Dropping this cancelling pole leaves a finite four-dimensional integrand for
each diagram:
\begin{equation}
  (-1)^n\Big[
    -W_{n-2,G}^{\mu_1\mu_2}(4)\ln\!\big(\Phi_G(\alpha) - \ii 0\big)
    - 2\,\partial_D W_{n-2,G}^{\mu_1\mu_2}(4)
  \Big],
  \label{eq:oneloop-finite}
\end{equation}
whose second term retains the exact finite $(D - 4)$ contribution.

\subsection{Physical phase-space point}
\label{subsec:gghhh-point}

In the gluon center-of-mass frame, $\bm{p}_3 + \bm{p}_4 + \bm{p}_5 = \bm{0}$,
so the three outgoing Higgs momenta lie in a plane.
We choose the benchmark point $\mathcal{P}_{\mathrm{phys}}$ of Table~II in the
main Letter ($m_t = 1$, $m_H^2 = 12/23$) so that the incoming beam axis does
not lie in that plane (Table~\ref{tab:momenta}).
With $t_{1i} = (p_1 - p_i)^2$, its invariants are
\begin{equation}
  s = 9,
  \qquad
  s_{34} = \frac{81}{23},
  \qquad
  s_{35} = \frac{741}{230},
  \qquad
  s_{45} = \frac{879}{230},
  \qquad
  t_{13} \approx -1.2176,
  \qquad
  t_{14} \approx -2.3917,
  \label{eq:pphys-invariants}
\end{equation}
above the $2m_H$, $2m_t$, $3m_H$, and $t\bar{t}H$ thresholds in $s$ and above
$4m_H^2$ in all three pair channels $s_{ij}$.

\begin{table}[!ht]
\caption{Four-momenta $p_i^\mu = (E_i,p_i^x,p_i^y,p_i^z)$ at
$\mathcal{P}_{\mathrm{phys}}$ in units of $m_t = 1$ ($m_H^2 = 12/23$).}
\label{tab:momenta}
\begin{ruledtabular}
\begin{tabular}{lrrrr}
Particle & $E$ & $p^x$ & $p^y$ & $p^z$ \\
\hline
$p_1$ (incoming $g$) & $+1.5000000000000000$ & $+0.0000000000000000$ & $+0.0000000000000000$ & $+1.5000000000000000$ \\
$p_2$ (incoming $g$) & $+1.5000000000000000$ & $+0.0000000000000000$ & $+0.0000000000000000$ & $-1.5000000000000000$ \\
$p_3$ (outgoing $H$) & $+0.9500000000000000$ & $+0.4936465907121603$ & $+0.0000000000000000$ & $+0.3702349430341202$ \\
$p_4$ (outgoing $H$) & $+1.0500000000000000$ & $-0.5486267856595040$ & $+0.5230204326527167$ & $+0.0788615663672939$ \\
$p_5$ (outgoing $H$) & $+1.0000000000000000$ & $+0.0549801949473436$ & $-0.5230204326527167$ & $-0.4490965094014142$ \\
\end{tabular}
\end{ruledtabular}
\end{table}

\subsection{Numerical results}
\label{subsec:gghhh-results}

Since $\lambda_3$ has mass dimension one while $g_t$ and $\lambda_4$ are
dimensionless, the four one-loop sectors have different mass dimensions.
Working in units of $m_t = 1$, the first row of Table~II in the main Letter
and Table~\ref{tab:tensor-L1} report the unweighted sum of all $50$ one-loop
diagrams,
\begin{equation}
  \Mhat_{\mathrm{tot}}^{(1),\mu_1\mu_2}
  \equiv \Mhat_{(3,0,0)}^{(1),\mu_1\mu_2}
       + \Mhat_{(2,1,0)}^{(1),\mu_1\mu_2}
       + \Mhat_{(1,2,0)}^{(1),\mu_1\mu_2}
       + \Mhat_{(1,0,1)}^{(1),\mu_1\mu_2}
  \qquad (m_t = 1),
  \label{eq:L1-unweighted-sum}
\end{equation}
corresponding to $g_t = \lambda_3/m_t = \lambda_4 = 1$.
Table~\ref{tab:gghhh-helicities} lists the helicity amplitudes for each
individual sector at $\mathcal{P}_{\mathrm{phys}}$, and
Tables~\ref{tab:tensor-L1} and~\ref{tab:tensor-L2} give all sixteen Lorentz
components.

\begin{table}[!ht]
\caption{Coupling-stripped helicity amplitudes for $gg\to HHH$ at
$\mathcal{P}_{\mathrm{phys}}$ ($m_t = 1$), using the $\mathrm{5pt}$
contributions at two loops.}
\label{tab:gghhh-helicities}
\begin{ruledtabular}
\begin{tabular}{clrr}
Loop order & Coupling sector & $\Mhat^{++}$ & $\Mhat^{+-}$ \\
\hline
$1$ & $g_t^3$ & $+7.435130 - 24.682895\,\ii$ & $-1.337434 - 0.261722\,\ii$ \\
$1$ & $g_t^2\lambda_3$ & $+2.972498 + 11.810078\,\ii$ & $+0.309353 - 0.091384\,\ii$ \\
$1$ & $g_t\lambda_3^2$ & $-0.881638 - 0.797832\,\ii$ & $0$ \\
$1$ & $g_t\lambda_4$ & $-0.875741 - 0.792496\,\ii$ & $0$ \\
$1$ & Unweighted sum & $+8.650248 - 14.463144\,\ii$ & $-1.028081 - 0.353106\,\ii$ \\
\hline
$2$ & $g_t^3\lambda_4$ & $-71.8156 + 19.3706\,\ii$ & $+1.3784 + 1.4378\,\ii$ \\
$2$ & $g_t^3\lambda_3^2$ & $+87.8171 + 45.5584\,\ii$ & $+0.0466 - 2.8862\,\ii$ \\
\end{tabular}
\end{ruledtabular}
\end{table}

Because the adaptive integration rule is deterministic, we estimate the
numerical uncertainty from the contour variation together with the Ward
residual
\begin{equation}
  w = \max\!\left(
    \max_\nu \frac{|p_{1\alpha}\Mhat^{\alpha\nu}|}{p_1^0},\;
    \max_\mu \frac{|\Mhat^{\mu\beta}p_{2\beta}|}{p_2^0}
  \right).
  \label{eq:ward-w}
\end{equation}
In Tables~\ref{tab:tensor-L1} and~\ref{tab:tensor-L2}, the integer in square
brackets is defined separately for the real and imaginary parts as the larger
of
$|\operatorname{Re}[\Mhat^{\mu_1\mu_2}(\eta_{\mathrm{ref}}) - \Mhat^{\mu_1\mu_2}(\eta_{\mathrm{alt}})]|$
(or $|\operatorname{Im}[\cdots]|$) and $w$, rounded up in units of the last
displayed digit, with $(\eta_{\mathrm{ref}},\eta_{\mathrm{alt}}) = (0.80,0.55)$
at $L = 1$ and $(1.00,0.75)$ at $L = 2$ (Sec.~\ref{subsec:contours}).

\begin{table}[!ht]
\caption{Lorentz components of the unweighted one-loop sum
$\Mhat_{\mathrm{tot}}^{(1),\mu_1\mu_2}$ (Eq.~\eqref{eq:L1-unweighted-sum}, $50$
diagrams) at $\mathcal{P}_{\mathrm{phys}}$ ($m_t = 1$).}
\label{tab:tensor-L1}
\begin{ruledtabular}
\begin{tabular}{ccrr}
$\mu_1$ & $\mu_2$ & $\operatorname{Re}\Mhat_{\mathrm{tot}}^{(1),\mu_1\mu_2}$ & $\operatorname{Im}\Mhat_{\mathrm{tot}}^{(1),\mu_1\mu_2}$ \\
\hline
$0$ & $0$ & $+6.7983730[2]$ & $-6.1046815[1]$ \\
$0$ & $1$ & $+0.3141720[3]$ & $-0.0736317[2]$ \\
$0$ & $2$ & $+0.2426469[3]$ & $-0.2340500[1]$ \\
$0$ & $3$ & $-6.7983730[2]$ & $+6.1046815[1]$ \\
$1$ & $0$ & $+0.0534208[1]$ & $+0.0736317[1]$ \\
$1$ & $1$ & $-8.6263257[1]$ & $+14.4760505[1]$ \\
$1$ & $2$ & $-0.3538373[1]$ & $+1.0389877[1]$ \\
$1$ & $3$ & $-0.0534208[3]$ & $-0.0736317[1]$ \\
$2$ & $0$ & $-0.3997692[1]$ & $+0.2340500[1]$ \\
$2$ & $1$ & $-0.3660122[1]$ & $+1.0520041[1]$ \\
$2$ & $2$ & $-8.6611548[2]$ & $+14.4624134[1]$ \\
$2$ & $3$ & $+0.3997692[4]$ & $-0.2340500[1]$ \\
$3$ & $0$ & $+6.7983730[1]$ & $-6.1046815[1]$ \\
$3$ & $1$ & $+0.3141721[3]$ & $-0.0736317[2]$ \\
$3$ & $2$ & $+0.2426469[3]$ & $-0.2340500[1]$ \\
$3$ & $3$ & $-6.7983730[1]$ & $+6.1046815[1]$ \\
\end{tabular}
\end{ruledtabular}
\end{table}

\begin{table}[!ht]
\caption{Lorentz components of the two-loop amplitudes
$\Mhat_{(3,0,1)}^{(2),\mathrm{5pt},\mu_1\mu_2}$ ($36$ diagrams) and
$\Mhat_{(3,2,0)}^{(2),\mathrm{5pt},\mu_1\mu_2}$ ($144$ diagrams) at
$\mathcal{P}_{\mathrm{phys}}$ ($m_t = 1$).}
\label{tab:tensor-L2}
\begin{ruledtabular}
\begin{tabular}{ccrrrr}
 & & \multicolumn{2}{c}{$g_t^3\lambda_4$ [$36$ diagrams, $(3,0,1)$]}
   & \multicolumn{2}{c}{$g_t^3\lambda_3^2$ [$144$ diagrams, $(3,2,0)$]} \\
\cmidrule(lr){3-4}\cmidrule(lr){5-6}
$\mu_1$ & $\mu_2$
  & $\operatorname{Re}\Mhat_{(3,0,1)}^{(2),\mathrm{5pt},\mu_1\mu_2}$
  & $\operatorname{Im}\Mhat_{(3,0,1)}^{(2),\mathrm{5pt},\mu_1\mu_2}$
  & $\operatorname{Re}\Mhat_{(3,2,0)}^{(2),\mathrm{5pt},\mu_1\mu_2}$
  & $\operatorname{Im}\Mhat_{(3,2,0)}^{(2),\mathrm{5pt},\mu_1\mu_2}$ \\
\hline
$0$ & $0$ & $-35.3090[6]$ & $-2.2848[4]$ & $+32.471[4]$ & $+33.947[2]$ \\
$0$ & $1$ & $-0.3731[4]$ & $-0.4158[4]$ & $+0.032[2]$ & $+0.756[2]$ \\
$0$ & $2$ & $-0.4786[4]$ & $+0.2194[4]$ & $+0.680[2]$ & $+0.331[2]$ \\
$0$ & $3$ & $+35.3090[4]$ & $+2.2851[4]$ & $-32.471[3]$ & $-33.946[3]$ \\
$1$ & $0$ & $+0.0597[4]$ & $-0.3285[4]$ & $-0.272[2]$ & $+0.255[2]$ \\
$1$ & $1$ & $+71.7804[4]$ & $-19.4489[4]$ & $-87.895[3]$ & $-45.471[2]$ \\
$1$ & $2$ & $+1.5161[4]$ & $-1.4135[4]$ & $-2.968[2]$ & $-0.126[2]$ \\
$1$ & $3$ & $-0.0597[4]$ & $+0.3285[4]$ & $+0.272[2]$ & $-0.254[2]$ \\
$2$ & $0$ & $+0.6600[4]$ & $+0.1302[4]$ & $-0.595[2]$ & $-0.844[2]$ \\
$2$ & $1$ & $+1.5161[4]$ & $-1.4135[4]$ & $-2.974[2]$ & $-0.125[2]$ \\
$2$ & $2$ & $+71.8507[4]$ & $-19.2924[4]$ & $-87.738[4]$ & $-45.640[2]$ \\
$2$ & $3$ & $-0.6602[4]$ & $-0.1301[4]$ & $+0.596[3]$ & $+0.843[2]$ \\
$3$ & $0$ & $-35.3090[4]$ & $-2.2849[4]$ & $+32.470[3]$ & $+33.946[2]$ \\
$3$ & $1$ & $-0.3731[4]$ & $-0.4158[4]$ & $+0.031[2]$ & $+0.757[2]$ \\
$3$ & $2$ & $-0.4788[4]$ & $+0.2195[4]$ & $+0.681[2]$ & $+0.330[2]$ \\
$3$ & $3$ & $+35.3089[4]$ & $+2.2849[4]$ & $-32.469[2]$ & $-33.946[6]$ \\
\end{tabular}
\end{ruledtabular}
\end{table}

\section{Physical and Numerical Checks}
\label{sec:checks}

\subsection{Ward identities}
\label{subsec:ward-check}

Gauge invariance requires
\begin{equation}
  p_{1\mu_1}\Mhat^{\mu_1\mu_2} = 0,
  \qquad
  \Mhat^{\mu_1\mu_2}p_{2\mu_2} = 0,
  \label{eq:ward-tensor-check}
\end{equation}
which for $p_{1,2} = \frac{\sqrt{s}}{2}(1,0,0,\pm 1)$ implies
$\Mhat^{0\mu_2} = \Mhat^{3\mu_2}$ and $\Mhat^{\mu_1 0} = -\Mhat^{\mu_1 3}$.
With $\|\Mhat\|_\infty = \max_{\mu_1,\mu_2}|\Mhat^{\mu_1\mu_2}|$, the
normalized Ward residuals in Table~II of the main Letter are
\begin{equation}
  r_{p_1}
  = \frac{\max_{\mu_2}\big|p_{1\mu_1}\Mhat^{\mu_1\mu_2}\big|}
         {p_1^0\,\|\Mhat\|_\infty},
  \qquad
  r_{p_2}
  = \frac{\max_{\mu_1}\big|\Mhat^{\mu_1\mu_2}p_{2\mu_2}\big|}
         {p_2^0\,\|\Mhat\|_\infty}.
  \label{eq:ward-residuals}
\end{equation}

In $gg\to HHH$, individual gauge-invariant subsets achieve residuals of
$9.8\times 10^{-12}\text{--}1.3\times 10^{-9}$ at one loop and
$5.3\times 10^{-6}\text{--}3.1\times 10^{-5}$ across all twelve $12$-diagram
subsets of $(3,2,0)$.
Planar and nonplanar diagrams are integrated on independent adaptive grids and
contours, so these cancellations take place between independently computed
pieces and test the full sum.
In $gg\to HH$ at Eq.~\eqref{eq:gghh-point}, $p_{1\mu}p_{2\nu}M^{\mu\nu}$ and
$p_{1\mu}e_{x,\nu}M^{\mu\nu}$ reach $1.7\times 10^{-16}$ at one loop and stay
below $7\times 10^{-7}$ in $\lambda_4 g_t^2$ and $\lambda_3^2 g_t^2$,
consistent with zero within the standard errors.

\subsection{Contour independence}
\label{subsec:contour-check}

We measure the change in the amplitude under a variation of the contour scale
$\eta$ by
\begin{equation}
  \Delta_\eta(\eta_{\mathrm{ref}},\eta_{\mathrm{alt}})
  = \frac{\big\|\Mhat(\eta_{\mathrm{alt}}) - \Mhat(\eta_{\mathrm{ref}})\big\|_\infty}
         {\big\|\Mhat(\eta_{\mathrm{ref}})\big\|_\infty},
  \qquad
  \|A\|_\infty = \max_{\mu_1,\mu_2}|A^{\mu_1\mu_2}|.
  \label{eq:delta-eta}
\end{equation}
At one loop ($\eta_{\mathrm{ref}} = 0.80$), $\Mhat_{\mathrm{tot}}^{(1)}$ gives
$\Delta_\eta = 1.9\times 10^{-8}$ at $\eta_{\mathrm{alt}} = 0.55$ and
$2.5\times 10^{-8}$ at $\eta_{\mathrm{alt}} = 1.05$ (the latter value is
reported in Table~II; individual sectors span
$2.8\times 10^{-10}\text{--}1.64\times 10^{-8}$).
At two loops ($\eta_{\mathrm{ref}} = 1.00$), Table~II reports
$\eta_{\mathrm{alt}} = 0.75$.
In $gg\to HH$, rescaling the two-loop contour parameter $\lambda$
(Sec.~\ref{subsec:contours}) by $2/3$ changes all sectors by less than their
standard errors.

\subsection{Heavy-top limit}
\label{subsec:heavy-top}

For $m_t^2 \gg s, m_H^2$, integrating out the top quark generates local
operators proportional to $G_{\mu\nu}^a G^{a,\mu\nu} H^n$.
Opposite-helicity amplitudes $\Mhat^{+-}$ are suppressed by
$\mathcal{O}(s/m_t^2)$ relative to $\Mhat^{++}$, while the leading
equal-helicity amplitudes are proportional to
\begin{equation}
  \Pi^{\mu_1\mu_2}
  = (p_1\cdot p_2)\,g^{\mu_1\mu_2} - p_2^{\mu_1}p_1^{\mu_2},
  \label{eq:pi-projector}
\end{equation}
with $\Pi^{++} = \Pi^{--} = +\frac{s}{2}$ and $\Pi^{+-} = \Pi^{-+} = 0$ under
Eq.~\eqref{eq:pol-vectors}.

At one loop, matching onto the heavy-top effective theory of
Ref.~\cite{deFlorian:2019app} gives the leading asymptotic behavior as
$m_t\to\infty$ of all four $gg\to HHH$ sectors:
\begin{align}
  \Mhat_{(1,0,1)}^{(1),\mu_1\mu_2}
  &\;\sim\;
  -\frac{4}{3\,m_t(s - m_H^2)}\,\Pi^{\mu_1\mu_2},
  \nonumber\\
  \Mhat_{(1,2,0)}^{(1),\mu_1\mu_2}
  &\;\sim\;
  -\frac{4}{3\,m_t(s - m_H^2)}
  \left(\sum_{3\le i<j\le 5}\frac{1}{s_{ij} - m_H^2}\right)\Pi^{\mu_1\mu_2},
  \nonumber\\
  \Mhat_{(2,1,0)}^{(1),\mu_1\mu_2}
  &\;\sim\;
  +\frac{4}{3\,m_t^2}
  \left(\sum_{3\le i<j\le 5}\frac{1}{s_{ij} - m_H^2}\right)\Pi^{\mu_1\mu_2},
  \nonumber\\
  \Mhat_{(3,0,0)}^{(1),\mu_1\mu_2}
  &\;\sim\;
  -\frac{8}{3\,m_t^3}\,\Pi^{\mu_1\mu_2}.
  \label{eq:heft-one-loop}
\end{align}
Reference~\cite{deFlorian:2019app} uses $\varepsilon_1\cdot\varepsilon_2 = -1$
for its spin-$0$ projection, whereas Eq.~\eqref{eq:pol-vectors} gives
$\varepsilon_{1+}\cdot\varepsilon_{2+} = +1$, reversing the overall sign of the
scalar coefficient.
At two loops, for $9m_H^2 < s \ll 4m_t^2$, contracting the five-top-line
subloop of $\Mhat_{(3,0,1)}^{(2),\mathrm{5pt}}$ to the effective $ggHHH$ vertex
leaves three one-loop scalar $HH\to HH$ bubbles in channels $(34)$, $(35)$,
and $(45)$, whose cuts fix the imaginary limit and whose ultraviolet divergence,
cut off at $m_t$, fixes the $\ln m_t^2$ slope:
\begin{align}
  m_t^3\,\operatorname{Im}\Mhat_{(3,0,1)}^{(2),\mathrm{5pt},\mu_1\mu_2}
  &\;\xrightarrow{\;m_t\to\infty\;}\;
  +\frac{4\pi}{3}\left(\sum_{3\le i<j\le 5}\beta_{ij}\right)\Pi^{\mu_1\mu_2},
  \qquad
  \beta_{ij} = \sqrt{1 - \frac{4m_H^2}{s_{ij}}},
  \nonumber\\
  \frac{\dd}{\dd\ln m_t^2}
  \Big[m_t^3\,\operatorname{Re}\Mhat_{(3,0,1)}^{(2),\mathrm{5pt},\mu_1\mu_2}\Big]
  &\;\xrightarrow{\;m_t\to\infty\;}\;
  +4\,\Pi^{\mu_1\mu_2}.
  \label{eq:heft-two-loop}
\end{align}

We test both limits by varying $m_t$ at fixed external momenta
$\mathcal{P}_{\mathrm{phys}}$ ($s = 9$, $m_H^2 = 12/23$).
At one loop ($m_t\in\{5,10,20,40\}$), doubling $m_t$ reduces the relative
$\|\cdot\|_\infty$ deviation from Eq.~\eqref{eq:heft-one-loop} by successive
factors of $4.12, 4.03, 4.01$ (triangles), $4.18, 4.04, 4.01$ (boxes), and
$4.35, 4.09, 4.02$ (pentagons), confirming $\mathcal{O}(s/m_t^2)$ convergence.

Table~\ref{tab:heft-L2} summarizes the two-loop test for
$\Mhat \equiv \Mhat_{(3,0,1)}^{(2),\mathrm{5pt}}$.
The imaginary part approaches the exact limit $+35.918$ with $\mathcal{O}(s/m_t^2)$
full-tensor deviations, and $(m_t^2/s)|\Mhat^{+-}/\Mhat^{++}|$ approaches a
constant as $m_t$ grows.
For the real part, the finite differences
$\Delta_{m_1\to m_2} = m_2^3\operatorname{Re}\Mhat^{++}(m_2) - m_1^3\operatorname{Re}\Mhat^{++}(m_1)$
give $\Delta_{5\to 10} = +23.16$ and $\Delta_{10\to 20} = +24.37$, approaching
$+4\ln(4)\Pi^{++} = +24.953$; Richardson extrapolation
$(4\Delta_{10\to 20} - \Delta_{5\to 10})/3 = +24.775$ agrees to $0.72\%$.

\begin{table}[!ht]
\caption{Heavy-top convergence of $\Mhat \equiv \Mhat_{(3,0,1)}^{(2),\mathrm{5pt}}$
at $\mathcal{P}_{\mathrm{phys}}$ ($s = 9$, $m_H^2 = 12/23$). The asymptotic
limit of $m_t^3\operatorname{Im}\Mhat^{++}$ in Eq.~\eqref{eq:heft-two-loop} is
$+35.918$.}
\label{tab:heft-L2}
\begin{ruledtabular}
\begin{tabular}{rrrr}
$m_t$ & $m_t^3\operatorname{Im}\Mhat^{++}$ & Full-tensor $\|\cdot\|_\infty$ dev. & $(m_t^2/s)|\Mhat^{+-}/\Mhat^{++}|$ \\
\hline
$5$  & $+36.80$ & $2.46\%$ & $0.00740$ \\
$10$ & $+36.12$ & $0.58\%$ & $0.00746$ \\
$20$ & $+35.97$ & $0.14\%$ & $0.00744$ \\
\end{tabular}
\end{ruledtabular}
\end{table}

\subsection{Threshold behavior}
\label{subsec:threshold}

Near the three-Higgs threshold $\sqrt{s} = 3m_H(1 + \delta)$ ($\delta\to 0^+$),
the outgoing Higgs momenta scale as $|\bm{p}_k| = \mathcal{O}(\sqrt{\delta})$.
Because the final-state Higgs bosons are spinless, the equal-helicity amplitude
$\Mhat^{++}$ approaches a finite $S$-wave limit, whereas the opposite-helicity
amplitude $\Mhat^{+-}$ ($D$-wave) vanishes as $\mathcal{O}(\delta)$, so
$\delta^{-1}|\Mhat^{+-}/\Mhat^{++}|$ approaches a constant.
When $3m_H < 2m_t$ ($m_t = 1.5$), the $t\bar{t}$ cut is closed: the one-loop
tensor $\Mhat^{(1),\mu_1\mu_2}$ is real, while $\operatorname{Im}\Mhat_{(3,0,1)}^{(2),\mathrm{5pt},++}$
turns on as $\sum_{i<j}\beta_{ij}(\delta) = \mathcal{O}(\sqrt{\delta})$ from
two-Higgs rescattering.
When $3m_H > 2m_t$ ($m_t = 1$), both real and imaginary parts approach finite
nonzero limits on top of the $\mathcal{O}(\sqrt{\delta})$ cusp.

Table~\ref{tab:threshold} tests both scaling laws using
$E_k - m_H = c_k(3m_H\delta)$ with $(c_3, c_4, c_5) = \frac{1}{18}(5,7,6)$,
keeping $\bm{p}_3$ in the $xz$ plane at
$(\cos\theta_3,\sin\theta_3) = (3/5,4/5)$ and the azimuth of $\bm{p}_4$ around
$\bm{p}_3$ at $(\cos\phi_4,\sin\phi_4) = (-3/5,4/5)$.
Each two-loop point takes $12\text{--}15\,\mathrm{s}$ ($90\,\mathrm{s}$ at $\delta = 0.010$ below $2m_t$).
At $m_t = 1.5$, the one-loop tensor remains real, while for noncoplanar
momenta the circular-polarization projection~\eqref{eq:pol-vectors} turns
$\Mhat^{(1),xy} \neq \Mhat^{(1),yx}$ into an $\mathcal{O}(10^{-6})$ imaginary
part of $\Mhat^{(1),++}$.  Both two-loop threshold ratios stabilize to
constants.

\begin{table}[!ht]
\caption{Near-threshold scaling of $\Mhat_{(3,0,1)}^{(2),\mathrm{5pt}}$ along
$\sqrt{s} = 3m_H(1 + \delta)$ ($m_H^2 = 12/23$), comparing $m_t = 1.5$
($3m_H < 2m_t$) with $m_t = 1.0$ ($3m_H > 2m_t$).}
\label{tab:threshold}
\begin{ruledtabular}
\begin{tabular}{rrrrrrr}
 & & \multicolumn{3}{c}{Below $2m_t$ ($m_t = 1.5$)}
   & \multicolumn{2}{c}{Above $2m_t$ ($m_t = 1.0$)} \\
\cmidrule(lr){3-5}\cmidrule(lr){6-7}
$\delta$ & $\sum_{i<j}\beta_{ij}$
  & $\Mhat_{(3,0,1)}^{(2),\mathrm{5pt},++}$
  & $\delta^{-1}|\Mhat^{+-}/\Mhat^{++}|$
  & $\operatorname{Im}\Mhat^{++}/\sum\beta_{ij}$
  & $\Mhat_{(3,0,1)}^{(2),\mathrm{5pt},++}$
  & $\delta^{-1}|\Mhat^{+-}/\Mhat^{++}|$ \\
\hline
$0.100$ & $1.1032$ & $+11.92 + 5.73\,\ii$ & $0.0555$ & $5.20$ & $+0.67 + 84.56\,\ii$ & $0.0839$ \\
$0.030$ & $0.6254$ & $+10.97 + 2.74\,\ii$ & $0.0541$ & $4.38$ & $+45.45 + 69.81\,\ii$ & $0.0938$ \\
$0.010$ & $0.3647$ & $+10.71 + 1.52\,\ii$ & $0.0538$ & $4.17$ & $+60.01 + 56.02\,\ii$ & $0.0979$ \\
$0.003$ & $0.2005$ & $+10.62 + 0.82\,\ii$ & $0.0537$ & $4.10$ & $+66.18 + 47.82\,\ii$ & $0.0998$ \\
\end{tabular}
\end{ruledtabular}
\end{table}

\section{Numerical Implementation}
\label{sec:implementation}

\subsection{Two-loop Schwinger-parameter parametrization}
\label{subsec:parametrization}

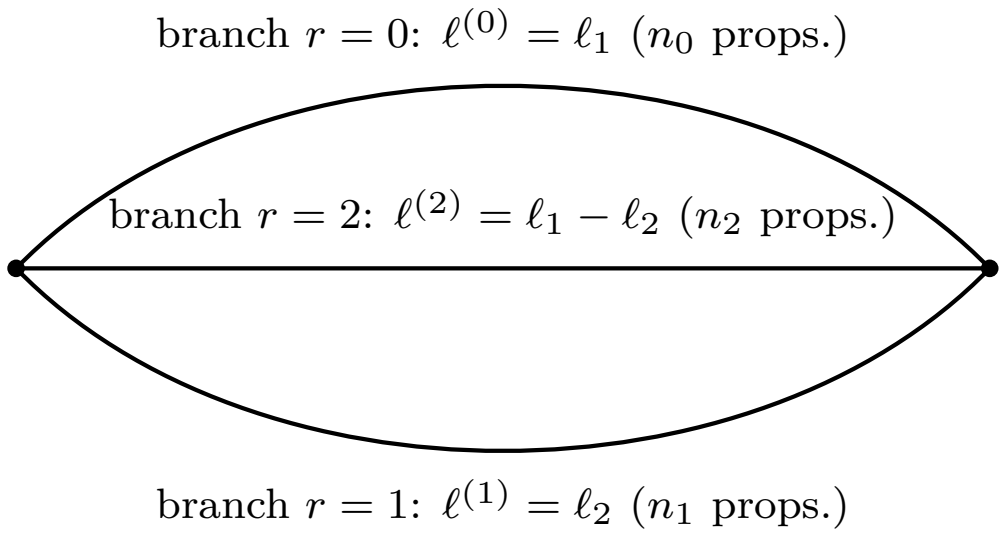
\begin{figure}[!ht]
\centering
\begin{tikzpicture}[scale=0.92,line width=0.8pt]
  \fill (-3.5,0) circle (1.8pt);
  \fill (3.5,0) circle (1.8pt);
  \draw (-3.5,0) .. controls (-1.8,1.75) and (1.8,1.75) .. (3.5,0);
  \draw (-3.5,0) -- (3.5,0);
  \draw (-3.5,0) .. controls (-1.8,-1.75) and (1.8,-1.75) .. (3.5,0);
  \node[above] at (0,1.38) {\footnotesize branch $r=0$: $\ell^{(0)}=\ell_1$ ($n_0$ props.)};
  \node[above] at (0,0.08) {\footnotesize branch $r=2$: $\ell^{(2)}=\ell_1-\ell_2$ ($n_2$ props.)};
  \node[below] at (0,-1.38) {\footnotesize branch $r=1$: $\ell^{(1)}=\ell_2$ ($n_1$ props.)};
\end{tikzpicture}
\caption{Three-branch two-loop structure after removing external tree
propagators, with propagator counts $(n_0,n_1,n_2)$ and loop momenta
$\ell^{(r)}$. External legs attach along the branches and are omitted.}
\label{fig:theta-core}
\end{figure}

In a seven- or eight-propagator two-loop diagram evaluated at $D = 4$, the
integrand carries $U_G^{-2}$ and $M^{-1}$, which become singular where
$U_G = \det M$ vanishes.
Where this happens does not depend on all $E$ Schwinger parameters individually.
After removing any external tree propagators, every two-loop diagram considered
here consists of two loops joined at two internal vertices.
Its $E = n_0 + n_1 + n_2$ loop propagators therefore fall into three branches
$r\in\{0,1,2\}$ (Fig.~\ref{fig:theta-core}).
All propagators along branch~$r$ carry the same loop momentum $\ell^{(r)}$
($\ell^{(0)} = \ell_1$, $\ell^{(1)} = \ell_2$, $\ell^{(2)} = \ell_1 - \ell_2$),
with momentum $\ell^{(r)} + k_{r,a}$ and mass $m_{r,a}$ ($0\le a\le n_r - 1$).

Along branch~$r$ we write $t_{r,a} = T_r\beta_a^{(r)}$, with branch total
$T_r = \sum_{a=0}^{n_r-1} t_{r,a}$ and $\sum_{a=0}^{n_r-1}\beta_a^{(r)} = 1$.
Completing the square along each branch then combines its propagators into a
single effective quadratic term,
\begin{equation}
  \sum_{a=0}^{n_r-1} t_{r,a}\big[(\ell^{(r)} + k_{r,a})^2 - m_{r,a}^2\big]
  = T_r\big[(\ell^{(r)} + \bar{p}_r)^2 - \bar{m}_r^2\big],
  \label{eq:branch-combine}
\end{equation}
with
\begin{equation}
  \bar{p}_r = \sum_{a=0}^{n_r-1}\beta_a^{(r)} k_{r,a},
  \qquad
  \bar{m}_r^2 = \sum_{a=0}^{n_r-1}\beta_a^{(r)}(m_{r,a}^2 - k_{r,a}^2) + \bar{p}_r^2.
  \label{eq:chain-eff}
\end{equation}
The $2\times 2$ Gaussian matrix of Eq.~(2) in the main Letter therefore depends
only on the three branch totals, with $M_{11} = T_0 + T_2$, $M_{12} = -T_2$,
$M_{22} = T_1 + T_2$, and determinant
$U_G(t) = T_0 T_1 + T_1 T_2 + T_2 T_0$.

Because $T_0, T_1, T_2 \ge 0$, $U_G(t)$ vanishes only when the one-loop subgraph
formed by two branches shrinks relative to the third.
Ordering the three branch totals into $3! = 6$ regions
$T_{\sigma(0)} \ge T_{\sigma(1)} \ge T_{\sigma(2)} \ge 0$ ($\sigma\in S_3$) and
setting $T_{\sigma(1)} = v_2\,T_{\sigma(0)}$ and
$T_{\sigma(2)} = v_1 v_2\,T_{\sigma(0)}$ ($v_1,v_2\in[0,1]$) isolates that
simultaneous contraction into the single variable $v_2 \to 0$,
\begin{equation}
  U_G(t) = T_{\sigma(0)}^2\,v_2\,U_0(v_1,v_2),
  \qquad
  U_0(v_1,v_2) = 1 + v_1 + v_1 v_2 \ge 1.
  \label{eq:U-factor}
\end{equation}
For $n_r = 1$ we have $\beta_0^{(r)} = 1$, while for $n_r \ge 2$ we map
$\Delta_{n_r-1}$ onto $[0,1]^{n_r-1}$ via nested unit-interval coordinates
$(y_1^{(r)},\dots,y_{n_r-1}^{(r)})\in[0,1]^{n_r-1}$,
\begin{equation}
  \beta_0^{(r)} = y_1^{(r)}, \qquad
  \beta_a^{(r)} = y_{a+1}^{(r)}\prod_{b=1}^{a}\big(1 - y_b^{(r)}\big)
  \;\;(1 \le a \le n_r - 2), \qquad
  \beta_{n_r-1}^{(r)} = \prod_{b=1}^{n_r-1}\big(1 - y_b^{(r)}\big),
  \label{eq:stick-breaking}
\end{equation}
with Jacobian
$J_{\mathrm{simp}} = \prod_{r=0}^2\prod_{a=1}^{n_r-2}(1 - y_a^{(r)})^{n_r - 1 - a}$
(empty products equal $1$), collecting $(v_1,v_2)$ and $\{y_a^{(r)}\}$ into
$u\in[0,1]^d$ ($d = E - 1$).

Assigning the rescaled branch weights $(w_0,w_1,w_2)$ according to
$w_{\sigma(0)} = 1$, $w_{\sigma(1)} = v_2$, and $w_{\sigma(2)} = v_1 v_2$,
the rescaled inverse matrix $\widetilde{M}^{-1}(u) = T_{\sigma(0)} M(t)^{-1}$,
rescaled exponent $\Omega_\sigma(u) = \Phi_G(t)/T_{\sigma(0)}$, and stationary
momenta $\ell_a^*(u)$ take the form
\begin{equation}
  \widetilde{M}^{-1}(u) = \frac{1}{v_2 U_0}
  \begin{pmatrix}
    w_1 + w_2 & w_2 \\
    w_2 & w_0 + w_2
  \end{pmatrix},
  \qquad
  \Omega_\sigma(u) = \sum_{r=0}^2 w_r\bar{m}_r^2
    - \frac{v_1 v_2}{U_0}(\bar{p}_0 - \bar{p}_1 - \bar{p}_2)^2,
  \label{eq:omega-W}
\end{equation}
and
\begin{equation}
  \ell_1^*(u) = -\bar{p}_0 + \frac{w_1 w_2}{v_2 U_0}(\bar{p}_0 - \bar{p}_1 - \bar{p}_2),
  \qquad
  \ell_2^*(u) = -\bar{p}_1 - \frac{w_0 w_2}{v_2 U_0}(\bar{p}_0 - \bar{p}_1 - \bar{p}_2),
  \label{eq:ell-star-hepp}
\end{equation}
where $v_2$ cancels explicitly in $w_1 w_2/v_2$ and $w_0 w_2/v_2$, keeping
$\ell_a^*(u)$ finite at $v_2 = 0$.
Combining the branch Jacobians $T_r^{n_r-1}$, the ordering Jacobian
$T_{\sigma(0)}^2 v_2$, and $U_G^{-2} = T_{\sigma(0)}^{-4} v_2^{-2} U_0^{-2}$
in $D = 4$, and factoring out $T_{\sigma(0)}^{E-5}\,\dd T_{\sigma(0)}$, gives
the unit-cube weight
\begin{equation}
  \mu_\sigma(u)
  = v_2^{n_{\sigma(1)} + n_{\sigma(2)} - 3}\,
    v_1^{n_{\sigma(2)} - 1}\,
    U_0(v_1,v_2)^{-2}\,
    J_{\mathrm{simp}}(u),
  \label{eq:mu-sigma}
\end{equation}
whose exponents of $v_1$ and $v_2$ are nonnegative integers across all six
orderings of every $gg\to HHH$ diagram.
Because every two-branch one-loop subdiagram in $gg\to HHH$ is ultraviolet
finite (Eq.~\eqref{eq:five-top-sub}), all factors of $v_2^{-1}$ from
$\widetilde{M}^{-1}$ inside $W_{k,G}^{\mu_1\mu_2}$ cancel against $\mu_\sigma$,
so $\mu_\sigma W_{k,G}^{\mu_1\mu_2}$ is smooth down to $v_2 = 0$ in all six
regions.

Integrating out the overall scale $T_{\sigma(0)}\in(0,\infty)$ directly in
$D = 4$ for $E \ge 7$ loop propagators and deforming $u\in[0,1]^d$ onto a
complex contour $u\mapsto\tilde{z}(u)$ yields
\begin{equation}
  \Mhat_G^{(2),\mu_1\mu_2}
  = (-1)^E\,\mathcal{C}_G \sum_{\sigma\in S_3}
    \int_{[0,1]^d}\dd^d u\;\det\!\left(\frac{\partial\tilde{z}}{\partial u}\right)
    \mu_\sigma(\tilde{z})\sum_{k=0}^{2}(E - 5 - k)!\;
    \frac{W_{k,G}^{\mu_1\mu_2}\!\big(\ell_a^*(\tilde{z}),(\widetilde{M}^{-1})_{ab}(\tilde{z})\big)}
         {[\Omega_\sigma(\tilde{z})]^{E - 4 - k}},
  \label{eq:wick-rep}
\end{equation}
where $\mathcal{C}_G = (2S_G)^{-1}\prod_{e\in\mathrm{tree}}(q_e^2 - m_H^2)^{-1}$
collects the color factor $1/2$, symmetry factor $S_G$, and any external tree
Higgs propagator, and $W_{k,G}^{\mu_1\mu_2}$ is evaluated with
$\widetilde{M}^{-1}(\tilde{z})$.

Generating the analytic numerators for all $230$ diagrams in \textsc{Form}
takes $1.4\,\mathrm{s}$.
At each integration point, the Gaussian matrix, its inverse, and
$\Phi_G$ are computed once and used for all sixteen Lorentz
components.
For the ten-thread runs in Table~II of the main Letter, the memory usage
does not exceed $433\,\mathrm{MiB}$ ($L = 1$), $645\,\mathrm{MiB}$
($g_t^3\lambda_4$), and $1708\,\mathrm{MiB}$ ($g_t^3\lambda_3^2$).

\subsection{Contour deformation}
\label{subsec:contours}

Above physical thresholds, the contour $u\mapsto\tilde{z}(u)$ must move the
zeros of $\Omega_\sigma$ (or $\Phi_r$) into the negative imaginary half-plane.
Where diagrams cancel divergences on a shared ultraviolet boundary, it must also
preserve that cancellation.
The deformation in Eq.~(18) of the main Letter acts directly on
$\Delta_G$ and keeps all shared loop-preserving faces fixed (Appendix~C of the
main Letter).
It is checked numerically in \texttt{gg\_to\_HH/}.
On the unit cube $[0,1]^d$, we use one contour for diagrams that are
individually ultraviolet finite and another for diagrams whose divergences
cancel across a shared boundary:
\begin{enumerate}
\item \emph{Bounded multiscale contour for $gg\to HHH$ (Table~II):}
  Every diagram in $\Mhat_{(3,0,1)}^{(2),\mathrm{5pt}}$ and
  $\Mhat_{(3,2,0)}^{(2),\mathrm{5pt}}$ is individually ultraviolet finite in
  $D = 4$, and the cancelling one-loop poles have already been removed in
  Eq.~\eqref{eq:oneloop-finite}.
  Each region $\sigma$ can therefore be deformed independently, with linear
  endpoint factors $u_j(1 - u_j)$.
  In multiscale five-point kinematics, however, $|\partial_j\Omega_\sigma(u)|$
  varies widely across $[0,1]^d$.
  We want the contour to yield $\operatorname{Im}\Omega_\sigma(\tilde{z}) < 0$
  near $\Omega_\sigma(u) = 0$, diminish at large $|\Omega_\sigma(u)|$, and keep
  $|\tilde{z}_j - u_j|$ bounded even where $|\nabla\Omega_\sigma(u)|$ is large.
  Normalizing the gradient by
  $\Omega_\sigma^2 + \frac{1}{4}|\nabla\Omega_\sigma|^2 + S_\sigma^2$ meets
  all three requirements:
  \begin{equation}
    \tilde{z}_j(u) = u_j - \ii\,\lambda_j\,u_j(1 - u_j)\,V_j(u),
    \qquad
    V_j(u) = \frac{\partial_j\Omega_\sigma(u)}
                  {\Omega_\sigma(u)^2 + \frac{1}{4}|\nabla\Omega_\sigma(u)|^2 + S_\sigma^2},
    \label{eq:rational-contour}
  \end{equation}
  where $S_\sigma$ is the characteristic mass-squared scale of the largest
  branch $\sigma(0)$,
  \begin{equation}
    S_\sigma = \max_{0\le a < n_{\sigma(0)}}\!\left\{
      m_{\sigma(0),a}^2,\;
      \max_{0\le b < n_{\sigma(0)}}\frac{1}{4}\big|(k_{\sigma(0),a} - k_{\sigma(0),b})^2\big|
    \right\},
    \label{eq:SF-sigma}
  \end{equation}
  and $\lambda_j > 0$ carries mass dimension two, set proportional to
  $\eta/\max_u[u_j(1 - u_j)|V_j(u)|]$ so that the dimensionless contour
  scale $\eta$ reported in Table~II directly bounds the maximum complex
  displacement in each coordinate $u_j$.
  At one loop, Eq.~\eqref{eq:rational-contour} with $\Omega_\sigma\to\Phi_G$
  acts on $[0,1]^2$ for triangles, while for boxes and pentagons one
  parameter is integrated analytically before deforming the remaining $n - 2$
  variables.

\item \emph{Tangential ultraviolet contour for $gg\to HH$ (Table~I):}
  In the four-top-line sectors $\lambda_4 g_t^2$ and $\lambda_3^2 g_t^2$, the
  $1/T_{\mathrm{top}}$ ultraviolet divergences cancel across the three
  orderings $r = 1,2,3$ in Eqs.~\eqref{eq:g3sqgt2-finite}
  and~\eqref{eq:g4gt2-finite}.
  We map Eq.~\eqref{eq:top-radial-coords} onto
  $x = (T_{\mathrm{top}},x_1,\dots,x_{d-1})\in[0,1]^d$.
  A linear factor $T_{\mathrm{top}}(1 - T_{\mathrm{top}})$ would tilt the three
  contours onto distinct complex slopes
  $\widetilde{T}_{\mathrm{top},r}/T_{\mathrm{top}} \to c_r \neq 1$ at
  $T_{\mathrm{top}} = 0$.
  It would thereby introduce a spurious logarithmic mismatch $-\ln c_r$ times
  the ultraviolet residue ($-12$ or $+24$).
  We therefore choose a factor vanishing quadratically at $T_{\mathrm{top}} = 0$,
  \begin{equation}
    \tilde{x}_j(x) = x_j - \ii\,\lambda\,b_j(x_j)\,\partial_j\Phi_r(x),
    \qquad
    b_0(T_{\mathrm{top}}) = T_{\mathrm{top}}^2(1 - T_{\mathrm{top}}),
    \qquad
    b_j(x_j) = x_j(1 - x_j) \;\; (j \ge 1),
    \label{eq:gghh-contour}
  \end{equation}
  with $\lambda > 0$ of mass dimension $-2$.
  The same parametrization, with five top-quark and two Higgs lines, is used
  for $\lambda_3 g_t^3$.
  The quadratic factor $T_{\mathrm{top}}^2$ enforces $\widetilde{T}_{\mathrm{top},r}/T_{\mathrm{top}} \to 1$
  for all three orderings, preserving both the local ultraviolet cancellation
  and the $+2\,g^{\mu\nu}$ remainder of Sec.~\ref{subsec:gghh-uv}.
\end{enumerate}

By Cauchy's theorem, the deformed integral equals the physical $-\ii 0$
amplitude and is independent of the deformation scale, provided the continuous
deformation from the real domain avoids singularities of the integrand.
We check this numerically across $[0,1]^d$ by keeping
$\operatorname{Re}U_0(\tilde{z}) > 0$ and avoiding the positive imaginary
branch cut of the one-loop logarithm in Eq.~\eqref{eq:oneloop-finite}.
Contour independence and gauge invariance are tested by $\Delta_\eta$
(Sec.~\ref{subsec:contour-check}) and the Ward identities
(Sec.~\ref{subsec:ward-check}).

\paragraph*{Ancillary code.}
The accompanying \texttt{anc/} archive verifies the identities
derived in the main Letter, reproduces Table~I (\texttt{gg\_to\_HH/}), and
provides a standalone C++20 implementation for one $12$-diagram
gauge-invariant subset ($6$ planar and $6$ nonplanar 1PI diagrams) of
$\Mhat_{(3,0,1)}^{(2),\mathrm{5pt}}$ at $\mathcal{P}_{\mathrm{phys}}$
(\texttt{gg\_to\_HHH/}).
Whereas the full Table~II calculation uses \textsc{Qgraf} and \textsc{Form} to
generate the numerators for all $230$ diagrams, the accompanying code includes
explicit numerators for that $12$-diagram subset.
Build instructions and file descriptions are given in the \texttt{README.md}
files.

\end{document}